%% file: main.tex
\documentclass[10pt,twocolumn,letterpaper]{article}

\usepackage{cvpr}              
\usepackage{amsmath,amssymb,bm}
\usepackage{booktabs} 
\usepackage{pifont}    
\usepackage{amssymb}  
\usepackage{booktabs,multirow,amsmath,amssymb,tabularx,graphicx,subcaption}
\usepackage{graphicx}
\usepackage{booktabs}
\usepackage{subcaption}
\usepackage{gensymb}
\usepackage{array}
\usepackage{overpic} 
\usepackage[dvipsnames]{xcolor}
\usepackage{lipsum} 
\usepackage{pbalance}
\usepackage[switch]{lineno}

\input{preamble}

\definecolor{cvprblue}{rgb}{0.21,0.49,0.74}
\usepackage[pagebackref,breaklinks,colorlinks,allcolors=cvprblue]{hyperref}

\title{X-Foam: Multi-Energy Computed Tomography with Voronoi Cells}

\author{
Janith Senanayaka$^{1*}$ \quad
Garner Thompson$^{1*}$ \quad
Alex Hanson$^{1,2*}$\\
Matthias Zwicker$^{1}$ \quad
Christopher Metzler$^{1}$\\[4pt]
$^{1}$University of Maryland, College Park \quad
$^{2}$University of Toronto\\[2pt]
{\small $^{*}$Equal contribution.}
}

\begin{document}

\twocolumn[{%
    \renewcommand\twocolumn[1][]{#1}%
    \maketitle
    \includegraphics[width=\linewidth]{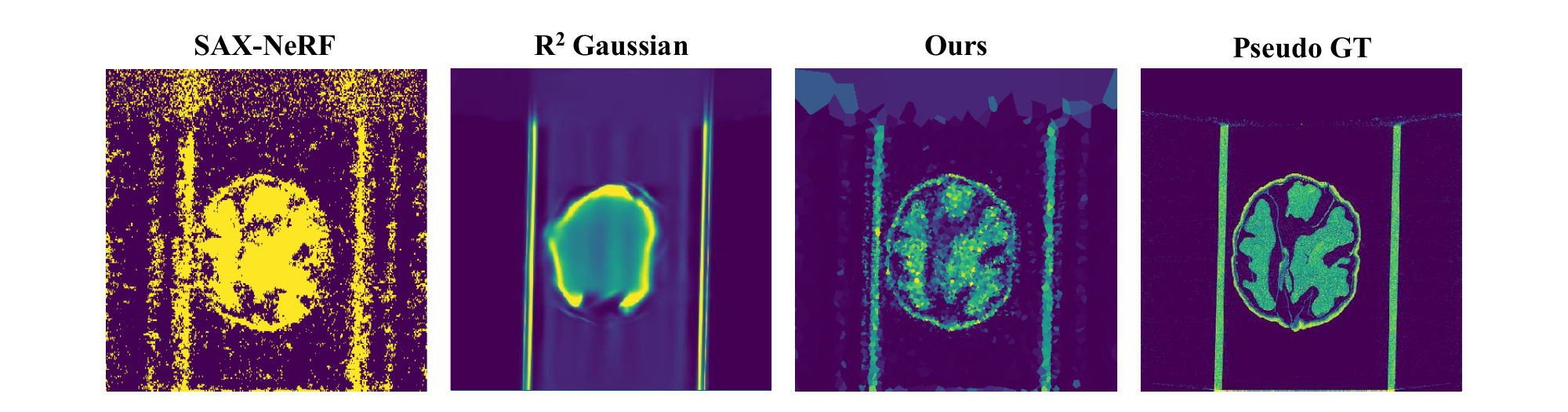}
    \vspace{-8mm}
    \captionsetup{type=figure}
    \caption{\textbf{X-Foam} is a robust general purpose CT reconstruction approach that matches or exceeds the reconstruction quality of existing methods often at much lower parameter counts. We show a particularly striking example where X-Foam is able to reconstruct the 3D geometry and attenuation of a walnut using only 20 viewing angles with observations occurring under the extremely low incident photon count of $I_0=3$ per ray. See Sect.~\ref{sec:sparse-and-noisy} for additional details. We demonstrate further capabilities of X-Foam including lower storage requirements, material decomposition, and additional regularization support below.}
    \label{fig:teaser}
    \vspace{6mm}
}]

\input{sec/0_abstract}    
\input{sec/introduction}

\input{sec/related_work}

\input{sec/background}

\input{sec/methodology}

\input{sec/experimental_results}
\input{sec/conclusion}

\section*{Acknowledgments}
This research was developed with funding from the
Defense Advanced Research Projects Agency (DARPA).
The views, opinions and/or findings expressed are those of the authors and should not be interpreted as representing the official views or policies of DARPA or the U.S.~Government.
Distribution Statement A: Approved for public release. Distribution is unlimited.

{
    \small
    \bibliographystyle{ieeenat_fullname}
    \bibliography{main}
}

\input{sec/X_suppl}

\end{document}

%% file: preamble.tex
\newcommand{\TODO}[1]{\textbf{\color{red}[TODO: #1]}}

\usepackage{graphicx}
\usepackage{amsmath}
\usepackage{amssymb}
\usepackage{algorithm}
\usepackage{algpseudocode}
\usepackage{booktabs}
\usepackage{blindtext}
\usepackage{overpic}
\usepackage{xspace}
\usepackage{colortbl}
\usepackage{xcolor}
\usepackage{pifont}
\usepackage{lipsum}
\usepackage{tikz}
\usepackage{microtype}
\usetikzlibrary{shadows.blur}
\usepackage{siunitx}

\definecolor{turquoise}{cmyk}{0.65,0,0.1,0.3}
\definecolor{purple}{rgb}{0.65,0,0.65}
\definecolor{dark_green}{rgb}{0, 0.5, 0}
\definecolor{orange}{rgb}{0.8, 0.6, 0.2}
\definecolor{red}{rgb}{0.8, 0.2, 0.2}
\definecolor{darkred}{rgb}{0.6, 0.1, 0.05}
\definecolor{blueish}{rgb}{0.0, 0.3, .6}
\definecolor{light_gray}{rgb}{0.7, 0.7, .7}
\definecolor{pink}{rgb}{0.9, 0, 0.6}
\definecolor{greyblue}{rgb}{0.25, 0.25, 1}
\definecolor{teal}{rgb}{0.0, 0.4, 0.4}
\definecolor{chocolate}{rgb}{1.0, 0.4, 0.0}

\definecolor{figred}{rgb}{0.8352941176470589, 0.24313725490196078, 0.30980392156862746}
\definecolor{figgreen}{rgb}{0.3070588235294118, 0.5498039215686275, 0.2749019607843137}
\definecolor{figblue}{rgb}{0.19607843137254902, 0.5333333333333333, 0.7411764705882353}

\renewcommand{\TODO}[1]{}

\usepackage{soul}
\setuldepth{foobar}

\renewcommand{\paragraph}[1]{\vspace{.5em}\noindent\textbf{#1}.}

\definecolor{color1}{rgb}{0.9, 0.65, 0.65}
\definecolor{color2}{rgb}{0.95, 0.8, 0.8}
\definecolor{color3}{rgb}{1.0, 0.9, 0.9}

%% file: sec/0_abstract.tex
\begin{abstract}

X-ray computed tomography (CT) plays a central role in scientific imaging, medical diagnostics, and nondestructive evaluation, motivating decades of research into faster, lower-dose, more sparsely sampled, and more accurate reconstruction methods with enhanced material discrimination and characterization capabilities. 
Recent advances in inverse differentiable rendering (IDR) have allowed researchers to move beyond inefficient voxel-based scene representations and enabled more efficient and higher fidelity volumetric reconstructions. 
However, existing IDR methods either do not provide explicit reconstructions of the scene volume or rely upon overlapping, non-physical representations. 
In this work we introduce X-Foam, an energy-resolved CT reconstruction framework that represents a volume as an adaptive 3D Voronoi cell partition with energy-dependent attenuation profiles in each cell. 
Representing the volume with explicit, non-overlapping cells provides a number of distinct advantages. 
Compared with voxel-based representations, the adaptive partition substantially reduces storage requirements---from approximately 500 MB to 10 MB in selected experiments---and supports efficient graph-based regularization for robust reconstruction from sparse, noisy measurements. 
Compared with implicit neural fields and overlapping Gaussian representations, the explicit partition provides a direct association between spatial regions and their attenuation spectra, facilitating improved material decomposition and identification. 
We demonstrate these advantages using simulated spectral CT and experimental photon-counting CT data. 
On synthetic benchmarks, X-Foam improves average reconstruction PSNR by 3+ dB over the strongest evaluated baseline while recovering spatially resolved material identities. 
On experimental data with added Poisson noise, graph-regularized X-Foam recovers internal structure from as few as 10 viewing angles at each of four axial scan positions and outperforms the evaluated baselines under the most severe noise conditions.

\end{abstract}

%% file: sec/introduction.tex
\section{Introduction}
\label{sec:intro}

Computed tomography (CT) is an imaging process in which the internal structure of a volume can be seen through applied X-Ray radiation. 
It is critical in medical, security, and research applications owing to its ability to non-invasively visualize internal anatomy and material composition. Nevertheless, CT comes with a tradeoff: more scans require more radiation, which could damage the material that scientists hope to understand.
Additionally, ionizing radiation can be harmful to patients undergoing scans making low-dose imaging critical in clinical settings.
As a result, CT reconstruction has become a central problem in computational imaging, aiming to recover high-quality volumes from sparse and noisy measurements.

Traditional CT reconstruction algorithms \cite{fdk, sart}, introduced decades ago, operate in image space with linearized physical approximations, leaving reconstructions rife with artifacts under perturbed and undersampled conditions. Inverse differentiable rendering reframes CT as a 3D optimization problem where discrepancies in predictions measurements to the measurements causes updates in an underlying 3D scene. Approaches in recent years have therefore yielded better results due to their operation in 3D space and strength on sparser view sets. Techniques like Neural Radiance Fields (NeRF) \cite{nerf} have inspired CT-based methods of its own \cite{sax_nerf, naf}, but these often require extensive training time and lack multispectral capabilities. Current 3D Gaussian Splatting \cite{3dgs} methods \cite{r2_gaussian, x_gaussian, gao2024ddgsctdirectiondisentangledgaussiansplatting} offer fast predictions, but these models are also oversimplified and do not reliably preserve the physical CT process. Moreover, some rely on traditional CT algorithms to carry the brunt of the X-Ray physics, undermining the effectiveness of the method. Furthermore, 3DGS methods inevitably suffer on material decomposition tasks due to overlaps in Gaussians, leaving inaccuracies in the CT reconstruction process.

With the recent emergence of energy-resolved photon counting detectors~\cite{flohr_photon-counting_2020}, multispectral reconstruction offers a solution to many of these problems. To that end, we propose X-Foam, a first-of-its-kind CT multispectral reconstruction model based on foam reconstructive techniques.
Energy-resolved modeling is useful for two reasons. 
First, physical X-Ray systems emit a wide energy spectrum of rays during measurement collection. 
Secondly, materials exhibit energy-dependent attenuation. 
Our multispectral-aware model therefore is able to more accurately model the true physical process of CT, giving higher quality reconstructions. 
Having access to multispectral measurements allows for an understanding of the material composition of volumes simply by observing the attenuation across the energy spectrum. 
Our model's rendering of multispectral measurements allows us to better model the rendering process and enables our approach to be highly effective across real-world PCCT datasets where previous models struggle.

We introduce the following contributions:

\begin{itemize}

    \item \textbf{Robust reconstruction under extreme acquisition conditions.}
    We demonstrate effective reconstruction from sparse-view, heavily noise-corrupted measurements in which X-Foam recovers meaningful structure while prior models struggle.

    \item \textbf{Compact volumetric representation.}
    X-Foam substantially reduces storage requirements compared with voxel grids, requiring approximately 10 MB versus 500 MB in our experiments. Our model also requires substantially fewer parameters than prior models.

    \item \textbf{Graph-based regularization.}
    We exploit the graph structure induced by the Voronoi partition to incorporate graph signal processing techniques. We demonstrate the effectiveness of graph total variation for sparse-view, noisy walnut CT reconstruction.

    \item \textbf{Material characterization.}
    We experimentally investigate dictionary learning for material decomposition and identification. 

\end{itemize}

%% file: sec/related_work.tex
\section{Related Work}
\label{sec:related_work}

X-ray CT reconstruction has been an area of interest and exploration for decades. Most models follow the algorithmic approach proposed in FDK \cite{fdk} and SART \cite{sart}, with some approaches continuing to use the algorithms in assisting reconstruction \cite{leap}. Recent neural network approaches \cite{unet_2018, gan_sart} include FDK and SART to inform their respective U-Net and GAN models.

Other neural approaches \cite{intratomo, naf, sax_nerf} depart from the decades-old reconstructive algorithms in favor of a fully neural approach to solving the CT reconstruction problem, thereby implicitly representing the volume. NAF and SAX-NeRF \cite{naf, sax_nerf}, inspired by neural radiance fields \cite{nerf}, apply techniques from computer vision's latest 3D reconstruction models into a new optical domain. 3D Gaussian Splatting \cite{3dgs} approaches such as X-Gaussian \cite{x_gaussian}, X$^2$-Gaussian \cite{x2_gaussian}, R$^2$-Gaussian \cite{r2_gaussian}, X-Field \cite{xfield}, and Choi et al. \cite{Splat-Polychromatic} adapt the 3DGS approach for X-Ray tomography, in which they represent the volume as overlapping Gaussian primitives.

%% file: sec/background.tex
\section{Preliminary}
\label{sec:preliminary}

\subsection{X-ray image formation}

X-ray CT reconstructs an object's attenuation field from transmitted X-ray measurements acquired at multiple viewing angles~\cite{seibert_x-ray_2004,seibert_x-ray_2005}.
Let $\mathbf{x}_r(t)=\mathbf{s}_r+t\mathbf{d}_r$ parameterize ray $r$, where $\mathbf{s}_r$ is its source position, $\mathbf{d}_r$ is its unit direction, and $t_r^{\mathrm{in}}$ and $t_r^{\mathrm{out}}$ delimit the reconstruction domain.

\paragraph{Monoenergetic model}
The Beer--Lambert law~\cite{kak1988principles} gives
\begin{equation}
    \widehat{I}_r=I_r^0 e^{-a_r},
    \qquad
    a_r=\int_{t_r^{\mathrm{in}}}^{t_r^{\mathrm{out}}}
    \mu\bigl(\mathbf{x}_r(t)\bigr)\,dt,
    \label{eq:beer-lambert}
\end{equation}
where $\mu$ is the linear attenuation coefficient and $I_r^0$ is the unattenuated signal.
For positive observed measurements $I_r$, define
\begin{equation}
    T_r=I_r/I_r^0,
    \qquad
    a_r^{\mathrm{obs}}=-\log T_r.
    \label{eq:ct-eq}
\end{equation}
With negligible or corrected background contributions, noiseless measurements satisfy $a_r^{\mathrm{obs}}=a_r$, yielding a linear forward model in $\mu$ for fixed ray geometry.

\paragraph{Polychromatic model}
Practical sources emit a spectrum, and attenuation depends on photon energy.
For incident photon fluence spectrum $\Phi_r^0(E)$ and detector response $R_c(E)$ in channel $c$, the predicted normalized transmission is
\begin{equation}
    \widehat{T}_{rc}
    =
    \frac{\int_0^\infty R_c(E)\Phi_r^0(E)e^{-a_r(E)}\,dE}
         {\int_0^\infty R_c(E)\Phi_r^0(E)\,dE},
    \label{eq:spectral-measurement}
\end{equation}
where
\begin{equation}
    a_r(E)=
    \int_{t_r^{\mathrm{in}}}^{t_r^{\mathrm{out}}}
    \mu\bigl(\mathbf{x}_r(t),E\bigr)\,dt.
    \label{eq:spectral-line-integral}
\end{equation}
Unlike the monoenergetic case, $-\log\widehat{T}_{rc}$ is generally nonlinear in the attenuation field; a line-integral approximation holds when attenuation varies negligibly within each channel's effective energy range.
We capture this nonlinearity by modeling energy-dependent attenuation on a shared Voronoi partition, enabling energy-resolved projection rendering.

\subsection{Foam-Based Representation}
The representation of our reconstruction model is derived from \textit{Radiant Foam}~\cite{radfoam}. 
Radiant Foam partitions space into Voronoi cells, and this collection of space-filling cells is called a \textit{foam}.
However, Radiant Foam targets 3D scene reconstruction from posed images and parameterized each cell with a view-dependent color which is then volumetric rendered. Instead, we parameterize our foam-based representation to reflect the attenuation physics of X-ray CT.

%% file: sec/methodology.tex
\section{Proposed Method}
\label{sec:proposed-method}

\subsection{Spectral Voronoi Representation} 

\begin{figure}[t]
  \centering
  \includegraphics[width=1\linewidth]{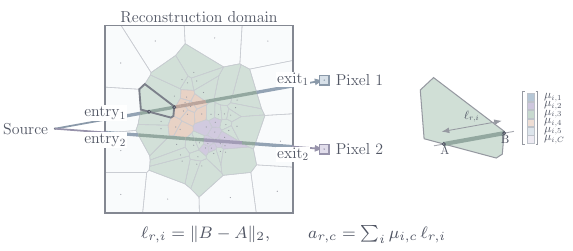}
   \caption{\textbf{Voronoi representation and line integral.} Our reconstruction uses a Voronoi partitioning of 3D space. Each Voronoi cell is parameterized by a spatial position,  defining the extent of of the cell and depicted as dot, and a vector of attenuation coefficients which are jointly learned. The output X-ray projection is calculated as line integrals from source to each detector pixel through these cells. The line integral calculation is \textit{exact} in this representation.}
   \label{fig:voronoi-partitioning}
\end{figure}

We represent the object using a shared Voronoi partition across energy channels. Let $\Omega\subset\mathbb{R}^{3}$ denote the reconstruction domain.
We represent the volume using $N$ Voronoi cells generated by positions
$\mathbf{P}=\{\mathbf{p}_i\}_{i=1}^{N}$
\begin{equation}
    V_i(\mathbf{P})
    =
    \left\{
        \mathbf{x}\in\Omega :
        \|\mathbf{x}-\mathbf{p}_i\|_2
        \leq
        \|\mathbf{x}-\mathbf{p}_j\|_2,\ \forall j
    \right\}.
\end{equation}
See Figure~\ref{fig:voronoi-partitioning} for an illustration. 

Each cell carries a nonnegative attenuation vector
$\bm{\mu}_i=(\mu_{i1},\ldots,\mu_{iC})^\top$ over $C$ energy channels.
The attenuation field in channel $c$ is
\begin{equation}
    \mu_c(\mathbf{x})
    =
    \sum_{i=1}^{N}
    \mu_{ic}\,\mathbf{1}_{V_i(\mathbf{P})}(\mathbf{x}).
\end{equation}

\subsection{Forward Projection}
For ray $r$, let $\mathbf{s}_r$ be its source position and $\mathbf{d}_r$ its unit direction. 
Its intersection length with cell $i$ is
\begin{equation}
    \ell_{ri}(\mathbf{P})
    =
    \int_{t_r^{\mathrm{in}}}^{t_r^{\mathrm{out}}}
    \mathbf{1}_{V_i(\mathbf{P})}
    \bigl(\mathbf{s}_r+t\mathbf{d}_r\bigr)\,dt.
\end{equation}
Consequently, the ray attenuation is
\begin{equation}
    a_{rc}(\mathbf{P})
    =
    \int_{t_r^{\mathrm{in}}}^{t_r^{\mathrm{out}}}
    \mu_c(\mathbf{s}_r+t\mathbf{d}_r)\,dt
    =
    \sum_{i=1}^{N}\ell_{ri}(\mathbf{P})\,\mu_{ic}.
    \label{eq:ray-attenuation}
\end{equation}
This line integral is \textit{exact} in our representation and is illustrated in Figure~\ref{fig:voronoi-partitioning}.

Under a monoenergetic or effective-energy model for each channel, the predicted normalized transmission is
\begin{equation}
    \widehat{T}_{rc}=\exp(-a_{rc}).
    \label{eq:transmission}
\end{equation}

\subsection{Data Fidelity}
Following \cite{radfoam}, we train with Adam using batches $\mathcal{B}$ of ray-channel pairs sampled across all views and detector pixels. We apply a smooth L1 loss to transmissions for noisy data and optical depths otherwise:
\begin{equation}
    \mathcal{L}_{\mathrm{data}}
    =
    \frac{1}{|\mathcal{B}|}
    \sum_{(r,c)\in\mathcal{B}}
    \ell_{\beta}\!\left(
    g(\widehat{T}_{rc})-g(T_{rc})\right),
    \label{eq:fidelity-smoothl1}
\end{equation}
where $g(T)=T$ for noisy data and $g(T)=-\log T$ otherwise, and
\begin{equation}
    \ell_{\beta}(x)=
    \begin{cases}
        x^2/(2\beta), & |x|<\beta,\\
        |x|-\beta/2, & \text{otherwise},
    \end{cases}
\end{equation}
with $\beta>0$ controlling the quadratic-to-linear transition.

\subsection{Graph Based Regularization}
\label{sec:graph-based-regularization}

Sparse, noisy projections leave reconstruction underdetermined, motivating priors beyond measurement fidelity.
Our Voronoi representation naturally supports graph-based regularization and post-processing through its cell-adjacency graph.
We alternate measurement-driven tessellation optimization with graph denoising, decoupling data fitting from the prior in the spirit of plug-and-play methods~\cite{venkatakrishnan_plug-and-play_2013,chan_plug-and-play_2016}.
This modular formulation accommodates graph signal processing methods and learned denoisers such as GNNs.
Operating directly on the compact cell representation also avoids dense voxelization and can reduce the cost of regularization.

\paragraph{Alternating reconstruction and denoising}
We impose the reconstruction prior through a separate denoising step.
Let's take $\mathbf{P}^{k}$ and $\mathbf{M}^{k}$ to be cell centers and attenuation values after $k$ data fidelity updates. During each denoising step, we freeze the Voronoi cell positions $\mathbf{P}^{k}$, construct a weighted graph $\mathcal{G}^{k}$, and update the attenuation by
\begin{align}
    \mathbf{P}^{k+1}
    &=
    \mathbf{P}^{k},
    \\
    \mathbf{M}^{k+1}
    &=
        (1-\alpha_k)\mathbf{M}^{k}
        +
        \alpha_k
        \mathcal{D}_{\theta_k}
        \bigl(\mathbf{M}^{k};\mathcal{G}^{k}\bigr),
    \label{eq:alternating-denoising}
\end{align}
where $\mathcal{D}_{\theta_k}$ is a graph denoiser and $\alpha_k\in [0,1]$.
The choice $\alpha_k=1$ directly replaces the attenuation by the
denoised result. Subsequent data-fidelity updates start from
$\mathbf{P}^{k+1}$ and $\mathbf{M}^{k+1}$, allowing repeated correction by the measurements.

\paragraph{Spatiospectral graph construction}
We associate one graph vertex with each Voronoi cell.
An undirected edge $\{i,j\}\in\mathcal{E}^{k}$ connects two cells sharing a Voronoi face. 
We define the edge weights as
\begin{equation}
    w_{ij}^{k}
    =
    \begin{cases}
    \exp\!\left[
        -\frac{\|\mathbf{p}_i^{k}
                    -\mathbf{p}_j^{k}\|_2^2}
               {2\sigma_x^2}
        -\frac{\|\bm{\mu}_i^{k}
                    -\bm{\mu}_j^{k}\|_2^2}
               {2C\sigma_\mu^2}
    \right]
    \hspace{-10pt}&;\{i,j\}\in\mathcal{E}^{k},
    \\[6pt]
    0 \hspace{-10pt}&; \text{otherwise},
    \end{cases}
    \label{eq:graph-weights}
\end{equation}
with $w_{ii}^{k}=0$.
Here $\sigma_x$ and $\sigma_\mu$ control spatial and spectral sensitivity, respectively. The factor $1/C$ averages the squared spectral difference over energy channels.

Nearby cells with similar attenuation spectra receive stronger coupling. 
Large spatial separation or spectral disagreement reduces coupling, limiting smoothing across material interfaces.
The weights are fixed within each filtering operation.

\begin{figure}[t]
  \centering
  \includegraphics[width=1\linewidth]{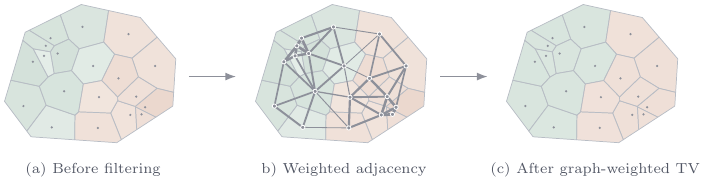}
   \caption{\textbf{Graph based regularization.} Graph based regularization methods can be applied efficiently on the adjacency graph induced by Voronoi partitioning. Applying total variation to the graph can remove attenuation variation and encourage piecewise constant behavior while preserving edges.}
   \label{fig:regulariztion}
\end{figure}

\paragraph{Graph TV denoiser}

For a fixed graph, we define graph total variation as
\begin{equation}
    \operatorname{TV}_{\mathcal{G}^{k}}(\mathbf{M})
    =
    \sum_{\{i,j\}\in\mathcal{E}^{k}}
    w_{ij}^{k}
    \bigl\|\bm{\mu}_{i}^k-\bm{\mu}_{j}^k\bigr\|_2,
    \label{eq:graph-tv}
\end{equation}
where $\bm{\mu}_{i}=\mathbf{M}_{i,:}$ contains all channels at cell $i$, and each undirected edge is counted once.
The TV denoiser is the nonnegative proximal map
\begin{equation}
\begin{aligned}
&\mathcal{D}_{\lambda_k}^{\mathrm{TV}}
    (\mathbf{M}^{k};\mathcal{G}^{k})
\\
&\quad =
\underset{\mathbf{X}\geq0}{\operatorname{arg\,min}}
\Bigl\{
    \tfrac12\|\mathbf{X}-\mathbf{M}^{k}\|_F^2
    + \lambda_k
      \operatorname{TV}_{\mathcal{G}^{k}}(\mathbf{X})
\Bigr\}.
\end{aligned}
\label{eq:tv-denoiser}
\end{equation}

The quadratic term keeps the filtered attenuation close to the current reconstruction, while the TV term suppresses differences along strongly weighted edges. 
Weakly weighted edges permit larger jumps, thereby favoring preservation of spectral discontinuities.
Figure~\ref{fig:regulariztion} illustrate the regularization process. 
We demonstrate the effectiveness of this in a reconstruction from sparse and noisy data experiment in Section~\ref{sec:sparse-and-noisy}. 

\paragraph{Graph median filter}
On the same graph $\mathcal{G}^{k}$, let $\mathcal{N}_i^{k}=\{\,j:\{i,j\}\in\mathcal{E}^{k}\,\}$ denote the cells adjacent to cell $i$, and let $\bar{\mathcal{N}}_i^{k}=\mathcal{N}_i^{k}\cup\{i\}$ be the same set including the cell itself. 
The graph median denoiser replaces each cell by the channelwise median over its closed neighborhood,
\begin{equation}
    \bm{\mu}_i \;\leftarrow\; \operatorname*{median}_{\,j\in\mathcal{N}(i)\cup\{i\}}\;\bm{\mu}_j ,
    \label{eq:graph-median}
\end{equation}

where $C$ is the number of channels. 
We demonstrate the effectiveness of this in metal artifact reduction experiment in Section~\ref{sec:metal-artifact-reduction}.

\subsection{Spectral Basis Representation}
\label{sec:dictionary-learning}

\begin{figure}[t]
  \centering
  \includegraphics[width=1\linewidth]{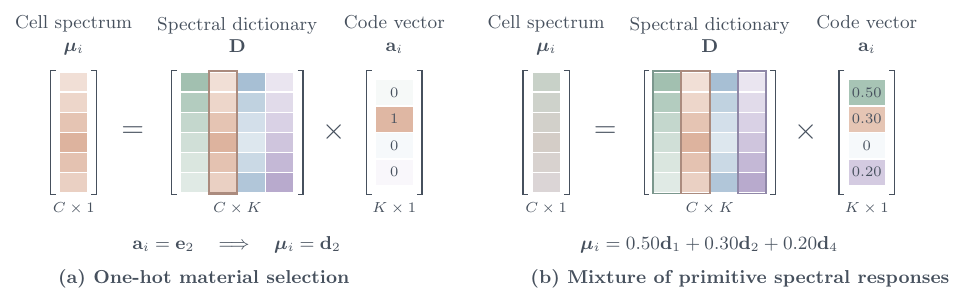}
   \caption{\textbf{Basis representation of cell attenuation spectra.}
    Each cell spectrum $\boldsymbol{\mu}_i$ is expressed as $\mathbf D\bm{\nu_i}$, where the columns of $\mathbf D\in\mathbb{R}_{+}^{C\times K}$ contain spectral atoms.
    (a) A one-hot code selects one material spectrum.
    (b) A nonnegative code combines multiple primitive responses to represent a mixture.
    }
   \label{fig:dictionary_learning}
\end{figure}

We represent the energy-dependent attenuation of each cell with spectral basis functions $\{\psi_b(E)\}_{b=0}^B$ as
\begin{equation}
    \mu_i(E)=\sum_{b=1}^{B}\nu_{ib}\psi_b(E),
    \label{eq:basis-representation}
\end{equation}
where $B$ is the number of basis functions.
For given number of channels $C$, 

the attenuation vector of cell $i$ can be represented as
\begin{equation}
    \bm{\mu}_i = \mathbf{D}\bm{\nu}_i
\end{equation}
where $\mathbf{D}\in \mathbb{R}^{C \times B}$ is the dictionary of spectral basis functions as columns. 
The basis can be chosen in two ways: populate it which attenuation profiles of given set of materials or in the case of mixtures, constituent material attenuation profiles.
Depending on the choice, we can impose the code vector $\bm{\nu}$ to be one-hot or allow it to identify constituent material compositions. 
See Figure~\ref{fig:dictionary_learning} for illustration. 

The dictionary and the codes are jointly learnable. 
This allows one to learn both attenuation profiles of each material and the composition codes. 
Consequently, by matching the learned profile with curves for actual materials, one can identify materials and using codes we can identify material of each Voronoi cell. 
This endows our method with material discrimination and characterization abilities.

\paragraph{Efficient polychromatic rendering}\label{sec:efficient-rendering}
When the number of spectral basis functions is small compared to the number of energy channels, ray integration can be performed more efficiently by accumulating basis coefficients along each ray rather than attenuation values at every channel.
One can then integrate transmitted spectra into detector channels in arbitrary resolution without the need to calculate more ray integrals.

%% file: sec/experimental_results.tex
\section{Experimental Results}

\subsection{Dataset}
Our first dataset uses LEAP \cite{leap} to simulate conebeam multispectral data. The simulation model projects through volumes of various material compositions in noiseless settings to generate detector measurements from a given angle and configuration of the scene. Raw detector measurements at 13 energy bins were gathered from an X-ray spectrum of 30 to 150 keV, with scenes consisting of objects composed of some mix of iodine, carbon, gold, gadolinium, and vacuum. We then generated the same data with only carbon and aluminum. 80 percent of the 360-view set was randomly sampled for training while the remaining 20 percent were used for evaluation. 

We also use a real PCCT dataset collected in Zhou et al. \cite{pcct}. The dataset consists of dual energy walnut scenes captured from 15-80 keV in various angles and positions. The dataset comes with 4 beds, each containing a fraction of the walnut at 1440 different viewing angles. We used the full information to generate a pseudo-ground truth 3D representation via LS and trained our model on sparse view sets of 20 and 10 viewing angles. To evaluate our model on noisy scenes, we artificially added Poisson noise to the real data to create noisy scenes like those seen in low-photon regimes. 

\subsection{Experiment Design}
Our model was trained on one NVIDIA RTX A5000 GPU for approximately 3 hours. The model ran with the Adam optimizer \cite{adam} on Pytorch \cite{pytorch} for 5000 iterations, densifying the Voronoi field to a maximum of 500,000 polyhedra. Results on these experiments are included in the following sections.

\subsection{Results}

We collect results on 3D Reconstruction and Material Decomposition experiments. Details of each are described in their respective sections. 

\begin{figure}[t]
\centering
\includegraphics[width=\linewidth]{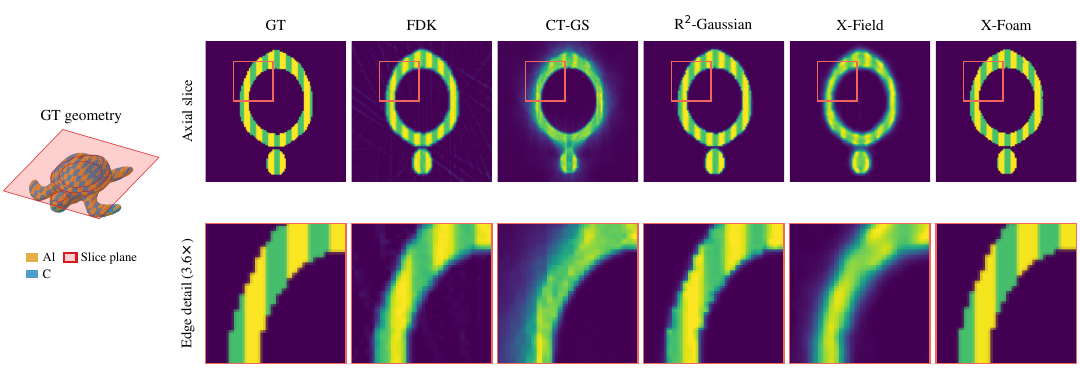}
\caption{\textbf{Axial reconstruction samples on the synthetic turtle data.} Results show cross-sections at 90 keV. The corresponding slice is attached. X-Foam achieves more accurate shading than baselines.}
\label{fig:turtle-al-c-axial}
\end{figure}

\begin{figure*}[t]
  \centering
  \includegraphics[width=0.9\textwidth]{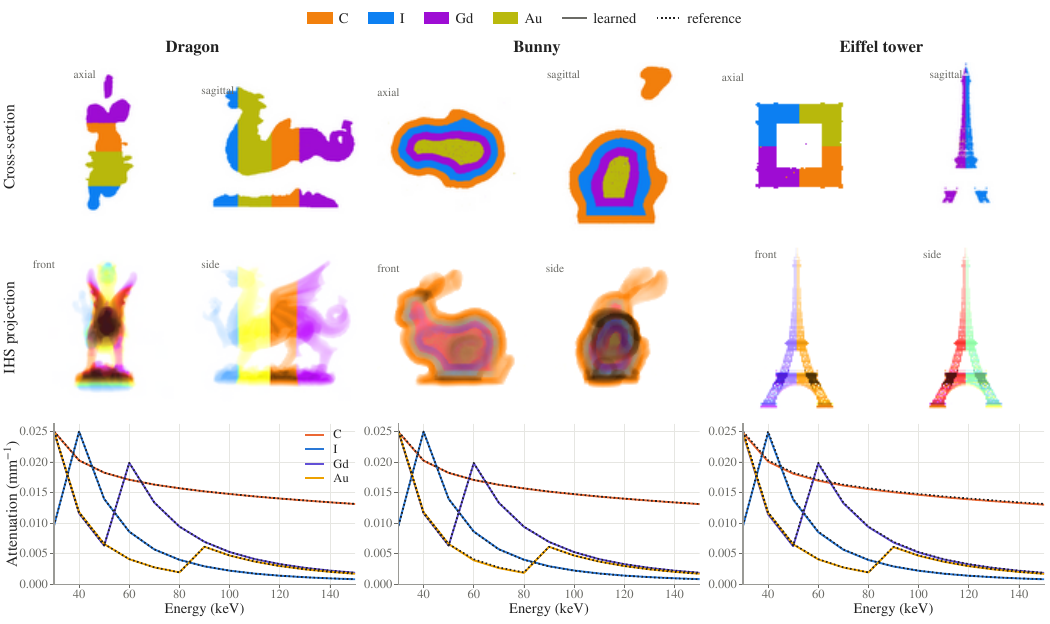}
  \caption{\textbf{Material decomposition for four-material (C / I / Gd / Au) scenes} Top: axial and sagittal cross-sections colored by assigned material. Middle: predicted IHS projections from the front and side; hue encodes material identity and intensity encodes optical depth. Bottom: learned (solid, colored by material) versus reference (dotted black) energy-dependent attenuation curves. X-Foam achieves accurate material decomposition.}
  \label{fig:material_decomposition_four}
\end{figure*}

\subsubsection{3D Reconstruction}
Our primary experiment is 3D reconstruction. We test our model on real and synthetic data and compare our learned attenuation slices to baseline methods. One baseline, called CT-GS, is our creation and is a multispectral X-Ray tomography model based on the 3D Gaussian Splatting approach detailed in R$^2$-Gaussian \cite{r2_gaussian}, which only runs on one energy level at a time. Its presence provides a fair comparison between otherwise-unexplored 3DGS multispectral methods and the X-Foam model. Nevertheless, we have included single spectrum baselines \cite{r2_gaussian} \cite{sax_nerf}  \cite{fdk} \cite{xfield} which were run independently on each energy level and therefore have more parameters and overall geometric flexibility.

Synthetic data experiments are assessed quantitatively in Table \ref{tab:synthetic-3d-reconstruction} and qualitatively in Figure \ref{fig:turtle-al-c-axial}. On noiseless, high-view data, the X-Foam model can recover better 3D structure and shading than those of baselines. Our method prevents overlap in the 3D representation and thus allows multiple energy bins to be correctly rendered with the same set of cells.

Real data experiments can be found in Tables \ref{tab:real-pcct-clean-noisy-3d} and \ref{tab:real-pcct-clean-3d}. Our method is able to deliver the highest-quality reconstruction results of any model. Evaluation numbers are derived by calculating a pseudo-GT volume using Least-Squares on 1440 training angles at each of 4 detector heights for a total of 5760 measurements. We test on 20 training angles and 10 training angles to show our model's capability in sparse-view domains.

\subsubsection{Material Decomposition}
Photon-counting detectors can measure energy-resolved X-ray projections, and polychromatic modeling of the X-ray attenuation process enables the learning of energy-dependent attenuation profiles. 
These learned attenuation profiles can be matched with known material profiles to identify and localize each material. 

This allows us to use dictionary learning to further regularize the solution and find the material matching more precisely. 
To this end, we test our model with added dictionary learning on the material decomposition task.

We use our synthetic data phantoms, first with C and Al materials and second with C, Au, Gd, and I, since each of these materials has a material profile unique from the others. Air (assumed to behave like a vacuum) is also present in the scene. Measurements are taken at 13 energy values to mimic the energy-resolved projections.
Note that to retain the accuracy of the forward model, we consider narrow band detection centered at the sampled energy values. 
Results are shown in Table \ref{tab:synthetic-material-assignment} for 3D reconstruction and in Figures~\ref{fig:material_decomposition_four} for visualization. 
We can see that the model was able to cluster the material and learned the true attenuation curves in near perfect accuracy.

\paragraph{Material Decomposition Feasibility}
We note that the precise material decomposition feasible only if the materials profiles satisfy some conditioning. 
The dictionary learning problem, while it may restrict potential materials, nevertheless is likely to leave the problem underdetermined for material classification. 
Learning the material dictionary $\bm{D}$ and composition vector $\bm{\nu}$ may still prove to be a difficult task for poorly-conditioned dictionaries \cite{dict_conditioning} \cite{dual_energy_invertibility}.

\begin{figure*}[t]
    \centering
    \includegraphics[width=0.8\textwidth]{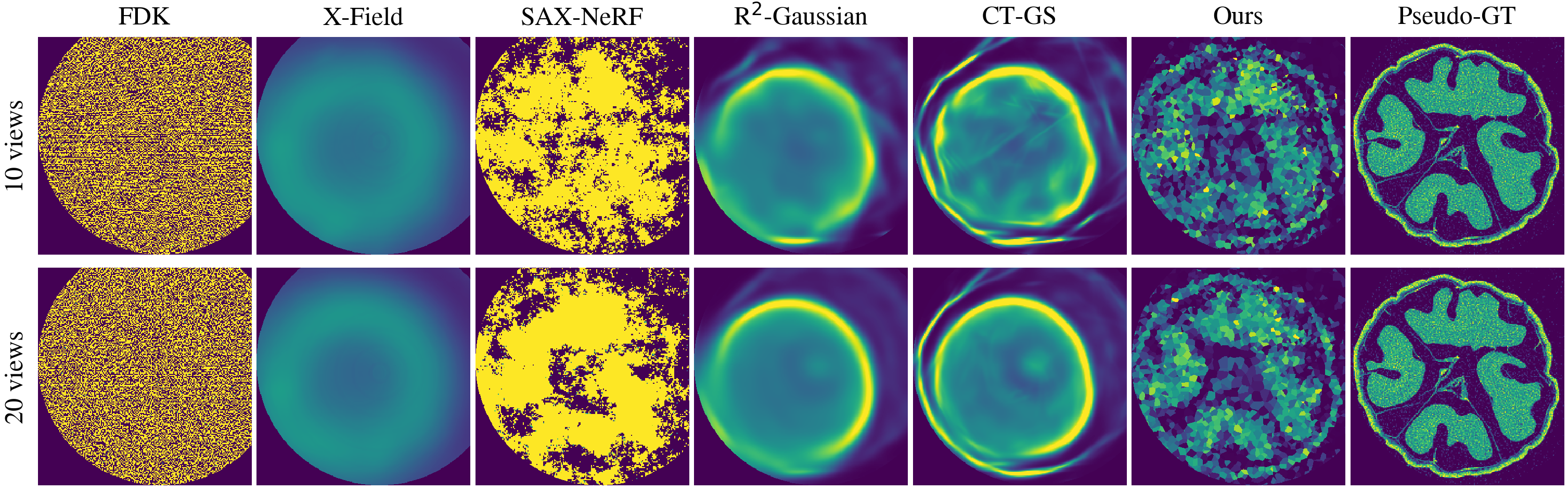}
    \caption{\textbf{Walnut-focused axial reconstruction comparison on real PCCT data
    with with heavy Poisson noise and sparse view angles. View count is labeled,
    photon count $I_0=3$.} X-Foam performs far better than baseline methods.
    This demonstrates X-Foams robustness in sparse reconstructions as low as
    10 views and heavy noise as low as three photons.}
    \label{fig:noisy-pcct-i03}
\end{figure*}

\begin{table*}[t]
\caption{\textbf{3D reconstruction on the Al/C and I/Gd/Au/C synthetic experiments.} Results are macro averages over all 13 energy bins (30--150 keV), evaluated against the GT attenuation volume on the full native grid. PSNR is in dB; MSE is in $\mathrm{mm}^{-2}$. Best in \textbf{bold}, second-best in \underline{underline}. X-Foam is reliably the strongest reconstruction model.}
\label{tab:synthetic-3d-reconstruction}
\centering
\setlength\tabcolsep{2.5pt}
\small
\resizebox{\textwidth}{!}{%
\begin{tabular}{l | rrr | rrr | rrr | rrr | rrr}
\toprule
 & \multicolumn{3}{c|}{FDK} & \multicolumn{3}{c|}{R$^2$-Gaussian} & \multicolumn{3}{c|}{X-Field} & \multicolumn{3}{c|}{CT-GS} & \multicolumn{3}{c}{X-Foam (Ours)} \\
Scene & PSNR $\uparrow$ & SSIM $\uparrow$ & MSE $\downarrow$ & PSNR $\uparrow$ & SSIM $\uparrow$ & MSE $\downarrow$ & PSNR $\uparrow$ & SSIM $\uparrow$ & MSE $\downarrow$ & PSNR $\uparrow$ & SSIM $\uparrow$ & MSE $\downarrow$ & PSNR $\uparrow$ & SSIM $\uparrow$ & MSE $\downarrow$ \\
\midrule
Dragon (Al/C) & 26.92 & 0.5392 & $1.88\!\times\!10^{-5}$ & \underline{36.39} & \underline{0.9954} & \underline{$2.26\!\times\!10^{-6}$} & 24.16 & 0.9025 & $3.74\!\times\!10^{-5}$ & 34.16 & 0.9914 & $7.93\!\times\!10^{-6}$ & \textbf{42.31} & \textbf{0.9992} & {\boldmath $6.49\!\times\!10^{-7}$} \\
Turtle (Al/C) & 32.15 & 0.9038 & $8.07\!\times\!10^{-6}$ & \underline{38.16} & \underline{0.9979} & \underline{$1.80\!\times\!10^{-6}$} & 28.11 & 0.9679 & $2.67\!\times\!10^{-5}$ & 27.29 & 0.8737 & $1.08\!\times\!10^{-5}$ & \textbf{42.73} & \textbf{0.9994} & {\boldmath $5.90\!\times\!10^{-7}$} \\
Bunny (Al/C) & 32.73 & 0.7135 & $3.89\!\times\!10^{-6}$ & \underline{39.93} & \underline{0.9961} & \underline{$8.32\!\times\!10^{-7}$} & 28.46 & 0.9337 & $1.14\!\times\!10^{-5}$ & 37.63 & 0.9949 & $3.02\!\times\!10^{-5}$ & \textbf{45.89} & \textbf{0.9991} & {\boldmath $3.48\!\times\!10^{-7}$} \\
Eiffel (Al/C) & 31.94 & 0.7640 & $6.14\!\times\!10^{-6}$ & \underline{36.88} & 0.9978 & \underline{$1.71\!\times\!10^{-6}$} & 28.62 & 0.9733 & $1.58\!\times\!10^{-5}$ & \underline{36.88} & \underline{0.9980} & $2.00\!\times\!10^{-6}$ & \textbf{39.06} & \textbf{0.9990} & {\boldmath $1.25\!\times\!10^{-6}$} \\
\midrule
Dragon (I/Gd/Au/C) & 30.04 & 0.6388 & $3.76\!\times\!10^{-7}$ & \underline{38.92} & \underline{0.9958} & \underline{$4.74\!\times\!10^{-8}$} & 28.98 & 0.9482 & $5.44\!\times\!10^{-7}$ & 38.44 & 0.9951 & $5.50\!\times\!10^{-8}$ & \textbf{52.86} & \textbf{0.9998} & {\boldmath $2.16\!\times\!10^{-9}$} \\
Turtle (I/Gd/Au/C) & \underline{34.20} & 0.9274 & \underline{$1.28\!\times\!10^{-7}$} & \textbf{39.29} & \textbf{0.9977} & {\boldmath $3.87\!\times\!10^{-8}$} & 30.79 & 0.9705 & $2.79\!\times\!10^{-7}$ & 30.87 & 0.7998 & $2.59\!\times\!10^{-7}$ & 29.53 & \underline{0.9869} & $3.56\!\times\!10^{-7}$ \\
Bunny (I/Gd/Au/C) & 28.54 & 0.6159 & $3.99\!\times\!10^{-7}$ & \underline{35.77} & \underline{0.9950} & \underline{$7.57\!\times\!10^{-8}$} & 25.24 & 0.9320 & $8.79\!\times\!10^{-7}$ & 35.29 & 0.9941 & $8.44\!\times\!10^{-8}$ & \textbf{40.50} & \textbf{0.9973} & {\boldmath $4.27\!\times\!10^{-8}$} \\
Eiffel (I/Gd/Au/C) & 34.63 & 0.8329 & $1.26\!\times\!10^{-7}$ & 39.10 & 0.9975 & $4.47\!\times\!10^{-8}$ & 33.04 & 0.9855 & $1.98\!\times\!10^{-7}$ & \underline{40.37} & \underline{0.9983} & \underline{$3.48\!\times\!10^{-8}$} & \textbf{41.82} & \textbf{0.9987} & {\boldmath $2.33\!\times\!10^{-8}$} \\
\midrule
Average & 31.39 & 0.7419 & $4.74\!\times\!10^{-6}$ & \underline{38.05} & \underline{0.9967} & \underline{$8.52\!\times\!10^{-7}$} & 28.42 & 0.9517 & $1.16\!\times\!10^{-5}$ & 35.12 & 0.9557 & $6.42\!\times\!10^{-6}$ & \textbf{41.84} & \textbf{0.9974} & {\boldmath $4.08\!\times\!10^{-7}$} \\
\bottomrule
\end{tabular}%
}
\end{table*}

\begin{table*}[t]
\caption{\textbf{3D reconstruction results on real PCCT data with added Poisson noise.} Scenes with heavy-noise settings, using 10 or 20 training angles per bed across four beds. All comparisons use the same all-bed, all-view nonnegative least-squares pseudo-ground truth (5760 views; 1000 iterations per energy channel), with a cylindrical mask applied to remove surrounding air. Bold and underlined values indicate the best and second-best distinct displayed scores within each acquisition condition, with ties sharing formatting. X-Foam outperforms other methods in noisy settings.}
\label{tab:real-pcct-clean-noisy-3d}
\centering
\small
\resizebox{\textwidth}{!}{%
\begin{tabular}{l|rrr|rrr|rrr|rrr}
\toprule
Method & \multicolumn{3}{c}{$I_0=1$, 10 views} & \multicolumn{3}{c}{$I_0=1$, 20 views} & \multicolumn{3}{c}{$I_0=3$, 10 views} & \multicolumn{3}{c}{$I_0=3$, 20 views} \\
 & PSNR $\uparrow$ & SSIM $\uparrow$ & MSE $\downarrow$ & PSNR $\uparrow$ & SSIM $\uparrow$ & MSE $\downarrow$ & PSNR $\uparrow$ & SSIM $\uparrow$ & MSE $\downarrow$ & PSNR $\uparrow$ & SSIM $\uparrow$ & MSE $\downarrow$ \\
\midrule
FDK & -43.07 & 0.1417 & 3.19e+07 & -40.04 & 0.1416 & 1.58e+07 & -38.98 & 0.1417 & 1.26e+07 & -35.94 & 0.1416 & 6.23e+06 \\
R$^2$-Gaussian & -17.94 & 0.4627 & 9.9e+04 & -17.93 & 0.4604 & 9.85e+04 & 11.19 & 0.1016 & 125 & 11.31 & 0.0981 & 124 \\
X-Field & -15.14 & 0.2549 & 5.21e+04 & -15.09 & 0.2569 & 5.15e+04 & \underline{12.23} & 0.1796 & \underline{101} & \underline{12.29} & 0.1840 & 99.1 \\
SAX-NeRF & -9.91 & 0.0020 & 1.55e+04 & -9.79 & 0.0023 & 1.5e+04 & -4.73 & 0.0252 & 4.77e+03 &  -4.78 & 0.0212 & 4.87e+03 \\
CT-GS & -18.04 & \underline{0.4987} & 1.17e+05 & -18.32 & \textbf{0.4979} & 1.16e+05 & 8.63 & 0.1217 & 219 & 9.31 & 0.1125 & 190 \\ \midrule
X-Foam w/o TV & \underline{8.75} & \textbf{0.5037} & \underline{217} & \underline{11.38} & \underline{0.4839} & \underline{117} & 9.95 & \textbf{0.6200} & 161 & 12.16 & \textbf{0.6457} & \underline{98.6} \\
X-Foam + TV 0.2 (Ours) & \textbf{11.17} & 0.1570 & \textbf{124} & \textbf{13.52} & 0.1878 & \textbf{73.1} & \textbf{12.88} & \underline{0.3650} & \textbf{83} & \textbf{14.96} & \underline{0.4160} & \textbf{52.8} \\
\bottomrule
\end{tabular}}
\end{table*}

\begin{table*}[t]
\caption{\textbf{3D material assignment on synthetic experiments.} All values are percentages. FG Acc. is voxel accuracy on GT foreground; mIoU and mF1 are macro averages over non-air material classes, including false positives in air. Labels use the full 13-energy physical attenuation spectrum and nearest Euclidean GT-dictionary matching, including an air class. Best results are \textbf{bold} and second-best distinct displayed results are \underline{underlined}.}
\label{tab:synthetic-material-assignment}
\centering
\setlength\tabcolsep{2.5pt}
\small
\resizebox{\textwidth}{!}{%
\begin{tabular}{l | rrr | rrr | rrr | rrr | rrr}
\toprule
 & \multicolumn{3}{c|}{FDK} & \multicolumn{3}{c|}{R$^2$-Gaussian} & \multicolumn{3}{c|}{X-Field} & \multicolumn{3}{c|}{CT-GS} & \multicolumn{3}{c}{X-Foam (Ours)} \\
Scene & FG Acc. $\uparrow$ & mIoU $\uparrow$ & mF1 $\uparrow$ & FG Acc. $\uparrow$ & mIoU $\uparrow$ & mF1 $\uparrow$ & FG Acc. $\uparrow$ & mIoU $\uparrow$ & mF1 $\uparrow$ & FG Acc. $\uparrow$ & mIoU $\uparrow$ & mF1 $\uparrow$ & FG Acc. $\uparrow$ & mIoU $\uparrow$ & mF1 $\uparrow$ \\
\midrule
Dragon (Al/C) & 96.07 & 85.96 & 92.25 & \underline{98.96} & \underline{96.23} & \underline{98.07} & 76.65 & 58.20 & 73.02 & 97.79 & 94.08 & 96.93 & \textbf{99.87} & \textbf{99.65} & \textbf{99.83} \\
Turtle (Al/C) & 98.77 & 93.33 & 96.50 & \textbf{100.00} & \textbf{99.82} & \textbf{99.91} & 82.16 & 65.73 & 79.30 & 94.10 & 89.14 & 94.18 & \underline{99.73} & \underline{99.33} & \underline{99.66} \\
Bunny (Al/C) & 99.43 & 99.17 & 99.58 & \underline{99.78} & \textbf{99.73} & \textbf{99.86} & 90.10 & 88.70 & 93.97 & 99.39 & 99.07 & 99.53 & \textbf{99.82} & \underline{99.61} & \underline{99.80} \\
Eiffel (Al/C) & 96.48 & 84.26 & 91.17 & \textbf{99.23} & \underline{93.94} & \underline{96.81} & 66.49 & 47.28 & 64.05 & 98.81 & 92.85 & 96.22 & \underline{98.86} & \textbf{97.26} & \textbf{98.61} \\
\midrule
Dragon (I/Gd/Au/C) & 96.34 & 93.05 & 96.36 & \underline{98.93} & \underline{98.00} & \underline{98.99} & 82.84 & 73.39 & 84.61 & 98.57 & 97.60 & 98.78 & \textbf{99.97} & \textbf{99.93} & \textbf{99.96} \\
Turtle (I/Gd/Au/C) & \underline{99.11} & \underline{97.81} & \underline{98.89} & \textbf{99.98} & \textbf{99.95} & \textbf{99.97} & 89.20 & 82.67 & 90.32 & 91.51 & 85.30 & 91.90 & 64.96 & 45.48 & 55.19 \\
Bunny (I/Gd/Au/C) & 97.28 & 88.37 & 93.46 & \textbf{98.69} & \underline{95.04} & \underline{97.41} & 80.33 & 60.65 & 73.68 & \underline{98.63} & \textbf{95.34} & \textbf{97.58} & 98.34 & 91.32 & 95.15 \\
Eiffel (I/Gd/Au/C) & 96.38 & 89.73 & 94.50 & \underline{98.66} & 95.47 & 97.67 & 81.55 & 68.81 & 81.14 & \textbf{99.35} & \textbf{97.44} & \textbf{98.69} & 98.62 & \underline{96.84} & \underline{98.39} \\
\midrule
Average & \underline{97.48} & 91.46 & 95.34 & \textbf{99.28} & \textbf{97.27} & \textbf{98.59} & 81.17 & 68.18 & 80.01 & 97.27 & \underline{93.85} & \underline{96.73} & 95.02 & 91.18 & 93.32 \\
\bottomrule
\end{tabular}%
}
\end{table*}

\begin{table}[t]
\caption{3D reconstruction on real PCCT data with no added noise, using 10 or 20 training angles per bed across four beds. All comparisons use the same all-bed, all-view nonnegative least-squares pseudo-ground truth (5760 views; 1000 iterations per energy channel). PSNR is in dB and uses the pseudo-GT channel max--min range; MSE is in $\mathrm{m}^{-2}$; Model Size is measured in MiB. While SAX-NeRF achieves slightly better results, our model uses a small fraction of the storage.}
\label{tab:real-pcct-clean-3d}
\centering
\setlength\tabcolsep{2.5pt}
\small
\resizebox{\columnwidth}{!}{%
\begin{tabular}{l | rrrr | rrrr}
\toprule
 & \multicolumn{4}{c|}{10 views/bed} & \multicolumn{4}{c}{20 views/bed} \\
Method & PSNR $\uparrow$ & SSIM $\uparrow$ & MSE $\downarrow$ & Model Size $\downarrow$ & PSNR $\uparrow$ & SSIM $\uparrow$ & MSE $\downarrow$ & Model Size $\downarrow$ \\
\midrule
FDK & 10.56 & 0.2125 & 151 & 686.00 & 14.40 & 0.2670 & 62.3 & 686.00 \\
R$^2$-Gaussian & 16.58 & 0.4610 & 37.1 & 31.73 & 18.21 & 0.5373 & 25.1 & 34.63\\
X-Field & 14.46 & 0.3128 & 63.5 & 51.00 & 14.56 & 0.3219 & 62.2 & 50.74 \\
SAX-NeRF & \textbf{18.54} & \textbf{0.7431} & \textbf{24.4} & 109.06 & \textbf{20.36} & \textbf{0.7774} & \textbf{16.3} & 109.06 \\
CT-GS & 16.59 & 0.5904 & 37.1 & 23.08 & 18.21 & 0.6799 & 25.4 & 23.52 \\ \midrule
X-Foam w/o TV & \underline{17.53} & \underline{0.7233} & \underline{30.9} & \textbf{3.63} & \underline{19.83} & \underline{0.7773} & \underline{18.3} & \textbf{3.69} \\
X-Foam + TV 0.2 & 17.52 & 0.6323 & 31.3 & \underline{3.85} & 19.70 & 0.7019 & 18.9 & \underline{3.85}\\
\bottomrule
\end{tabular}%
}
\end{table}

\subsubsection{Robustness to Sparse and Noisy Measurements} \label{sec:sparse-and-noisy}
We tested XFoam on the real dataset with sparse views and heavy Poisson noise-degraded measurements. Poisson noise was added artificially to simulate extreme low-photon acquisition conditions.

We considered both 20 and 10 training angle views, uniformly sampled around the Walnut and with Poisson noise with an incident photon count of $I_0=3$ per ray. 
Fig.~\ref{fig:noisy-pcct-i03} shows the resultant cross-sections. X-Foam recovers meaningful structure while baseline methods suffer dramatic drops in performance, particularly on the single-photon noise.

\subsubsection{Metal Artifact Reduction}
\label{sec:metal-artifact-reduction}

X-Foam is capable of reconstructing volumes in the presence of metal objects, where classical methods create streak metal artifacts. 
Following~\cite{Splat-Polychromatic}, we re-parameterize per-site attenuation curves as their function with two learnable parameters and used the same dataset. 

\begin{figure}[t]
  \centering
  \includegraphics[width=\columnwidth]{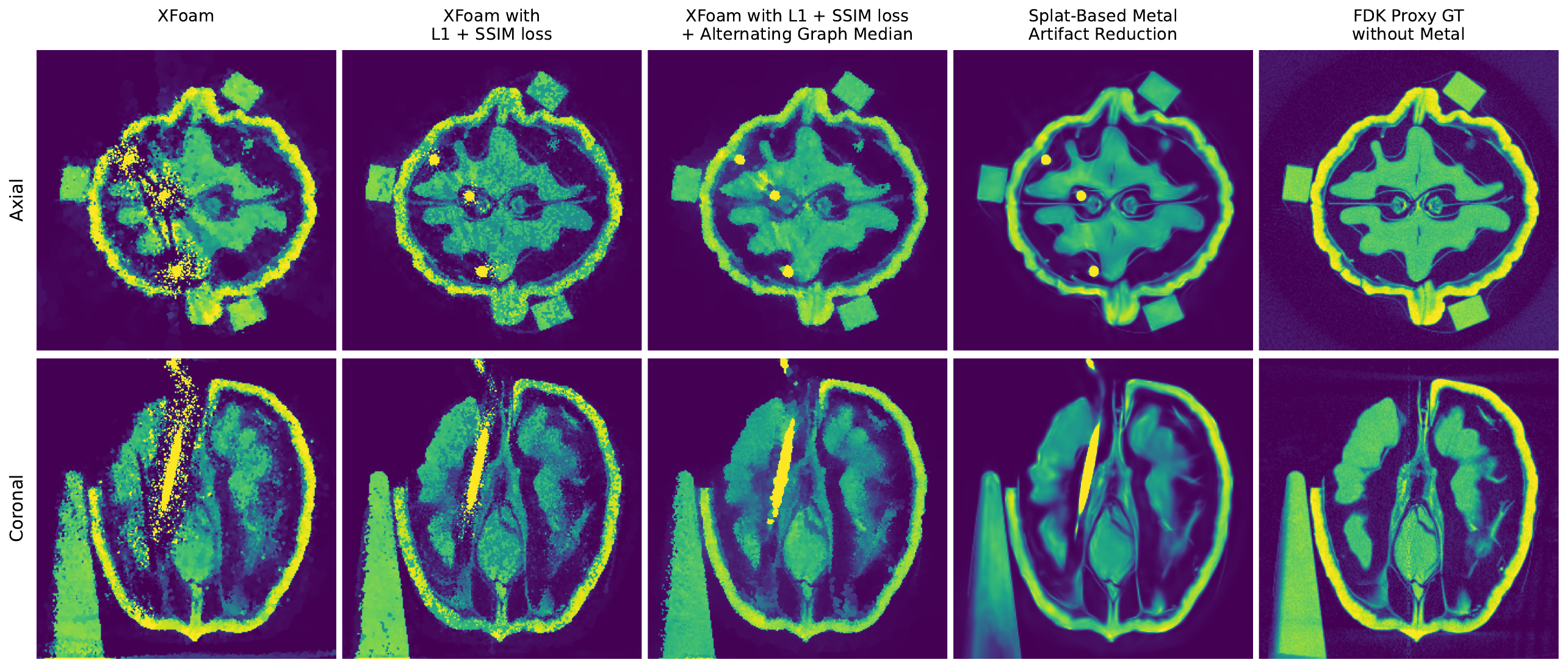}
  \caption{\textbf{Reconstructions of a real walnut with metal rods.}
  From left to right: XFoam with per-site $(a,b)$ coefficients; 
  the same model trained with the L1 + SSIM loss; 
  the same loss with an Alternating Graph Median filter applied to the per-cell coefficients every 50 iterations; 
  the splat-based metal artifact reduction baseline \cite{Splat-Polychromatic}; 
  and the FDK proxy reference without metal. 
  The L1 + SSIM loss suppresses much of the streaking around the metal pins, and the alternating graph median removes most of the remaining salt and pepper like noise while keeping the sharp shell and kernel edges.}
  \label{fig:metal-artifact-reduction}
\end{figure}

We first trained X-Foam with optical depth loss but strong metal artifacts, streaks and salt and pepper like noise around metal, still present between metal parts as can be seen from Figure~\ref{fig:metal-artifact-reduction}.
Then we changed the loss to $L1 +$ SSIM as~\cite{Splat-Polychromatic}. 
That helped reduce the strong streaks, but the salt and pepper noise was still present around metals.
We then added used our alternating reconstruction approach with graph median filter.
As can be seen from the Figure~\ref{fig:metal-artifact-reduction}, the noise is significantly reduced. 
This demonstrate X-Foam's metal artifact reduction capacity and the flexibility in applying regularizers. 

\subsubsection{Compact Volumetric Representation}
\begin{figure}[t]
\centering
\includegraphics[width=\columnwidth]{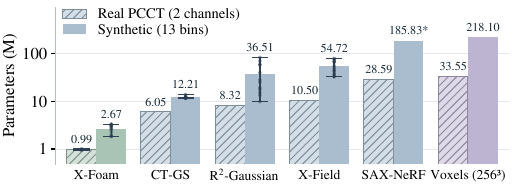}
\caption{\textbf{Parameter counts for different methods.} X-Foam is substantially more compact than existing baseline approaches.}
\label{fig:parameters}
\end{figure}

The learned parameter counts in the X-Foam model versus other baselines show that X-Foam is much more compact than even Gaussian methods, which rely on additional learned rotation and scaling parameters. 
Figure~\ref{fig:parameters} show these findings, and Table \ref{tab:real-pcct-clean-3d} shows that overall tensor storage is significantly cheaper.  
These findings are included in the supplement.
X-Foam is task adaptive representation, if the object of reconstruction has more fine grained features and gradual changes it needs more cells to represent it and the model will allocate more cells there. 
\color{black}

%% file: sec/conclusion.tex
\section{Conclusion}
We introduced X-Foam, a spectrally-resolved framework for X-ray CT reconstruction that combines an adaptive 3D Voronoi representation with a physically grounded polychromatic attenuation model. 
By jointly optimizing a shared spatial geometry across energy channels, X-Foam enables cross-spectral information sharing while accounting for energy-dependent attenuation, providing a natural foundation for emerging photon-counting CT systems. 
Its explicit partition supports exact line-integral evaluation, while its adaptive cells offer a compact alternative to uniform voxel grids. 
Experiments demonstrate the method's robustness under challenging sparse-view and low-photon conditions, including settings where baselines fail to recover meaningful structure. 
Furthermore, the induced graph structure enables the incorporation of graph-based priors, with graph total variation demonstrating improved reconstruction in sparse-view, noisy CT. 
We also investigate dictionary learning for material decomposition and identification. Together, these results establish X-Foam as a compact and extensible approach to physically grounded spectral CT reconstruction. 

%% file: sec/X_suppl.tex
\clearpage
\setcounter{page}{1}
\maketitlesupplementary

\section{Common Training Setup}
\label{sec:supp-common}
All XFoam models are optimized with Adam ($\epsilon=10^{-15}$) optimizer.
Site positions and attenuation parameters use separate learning rates with cosine decay.
Densification starts at $t_{\mathrm{dens}}^{\mathrm{start}}$ and stops at $t_{\mathrm{dens}}^{\mathrm{end}}$.
Each densification step grows the number of cells by a factor of $1.15$, and steps are at least 100 iterations apart.
Site positions are frozen at $t_{\mathrm{freeze}}$, after which only attenuation parameters are optimized.
The smooth L1 loss $\ell_\beta$ uses $\beta=1$ throughout.
Unless noted otherwise, all timings are wall-clock training times on a single NVIDIA RTX A5000 and exclude evaluation.

\section{Synthetic 3D Slice Data}
\begin{figure*}[t]
\centering
\begin{subfigure}[b]{0.49\textwidth}
    \includegraphics[width=\linewidth]{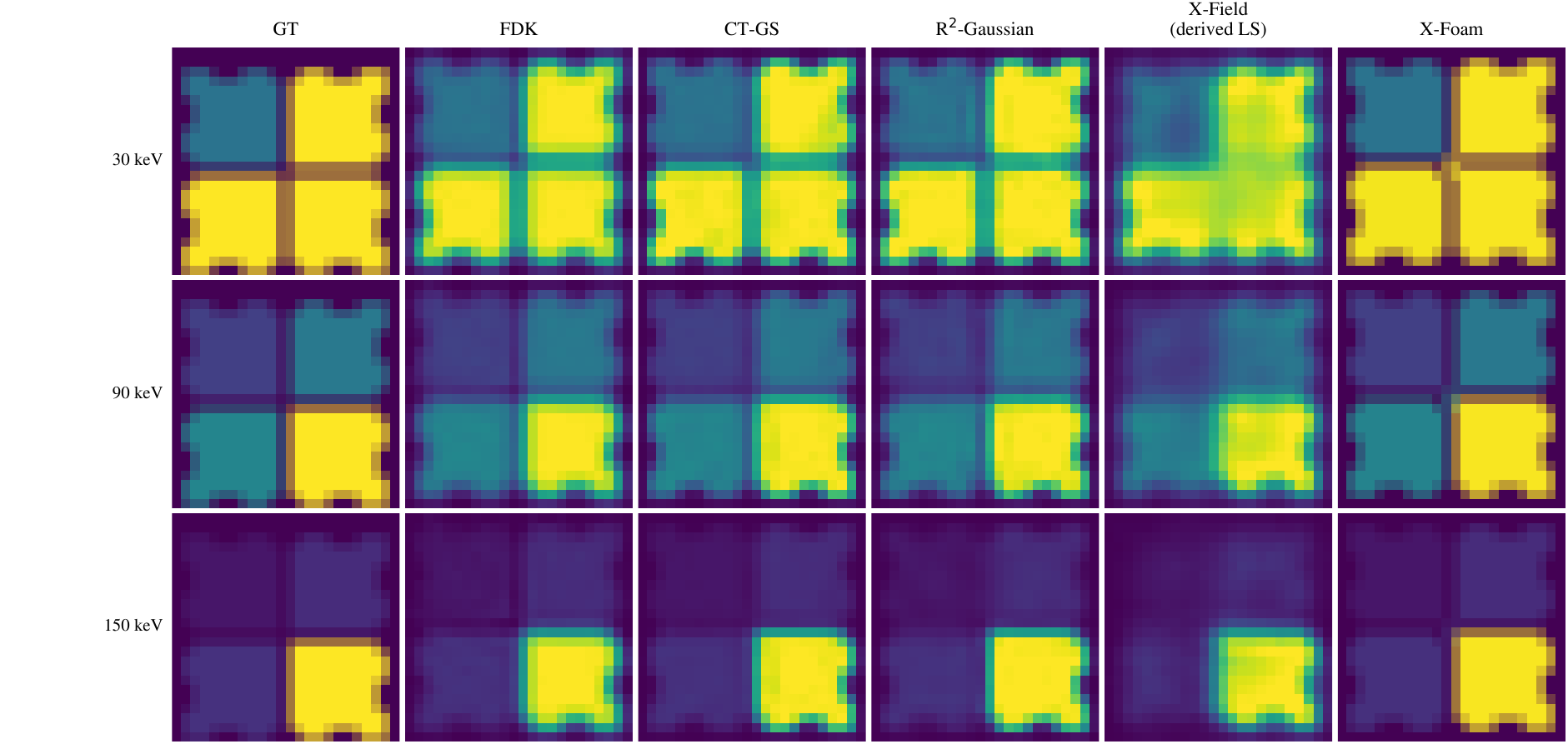}
    \caption{Eiffel Tower, 4-material}
\end{subfigure}
\begin{subfigure}[b]{0.49\textwidth}
    \includegraphics[width=\linewidth]{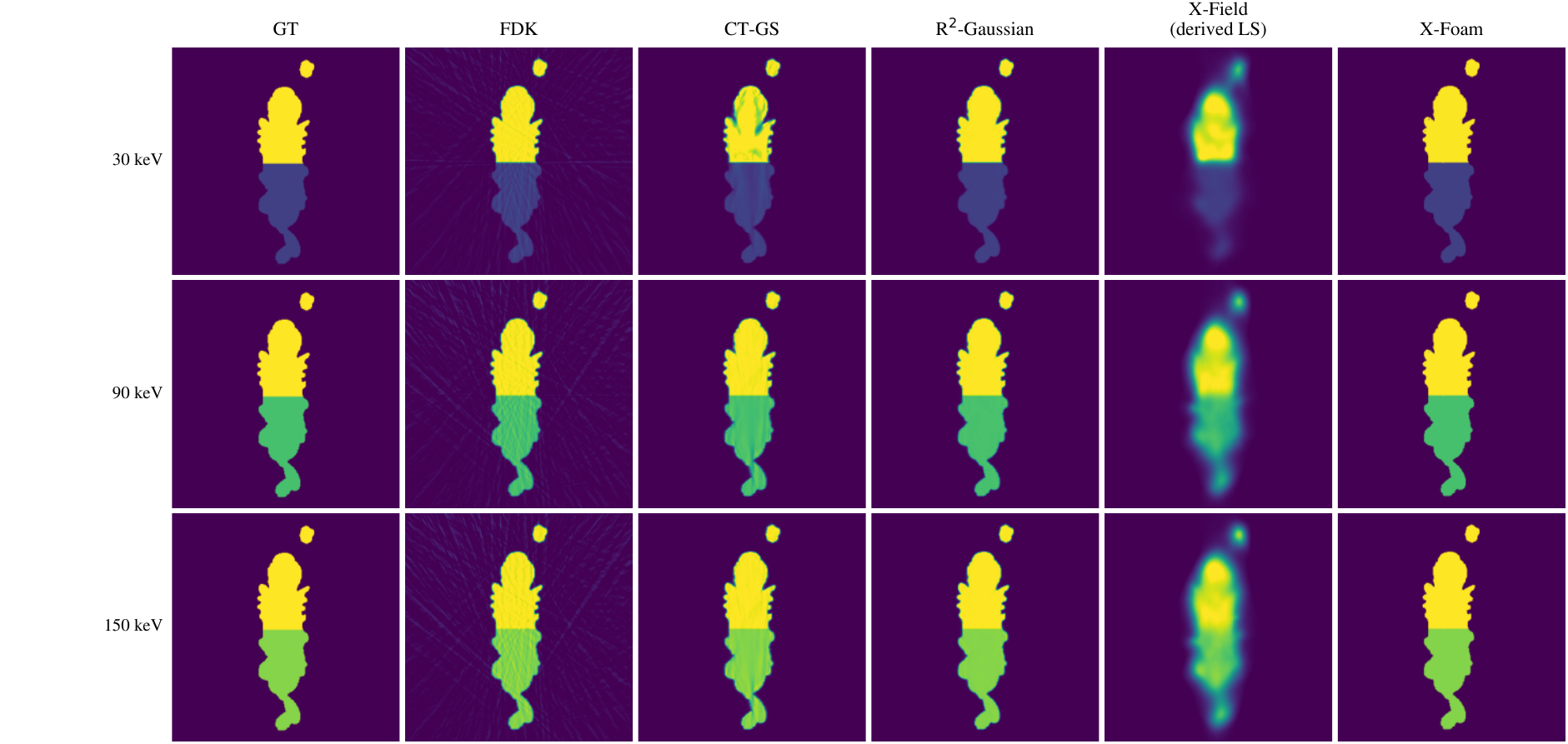}
    \caption{Dragon, 2-material}
\end{subfigure}

\begin{subfigure}[b]{0.49\textwidth}
   \includegraphics[width=\linewidth]{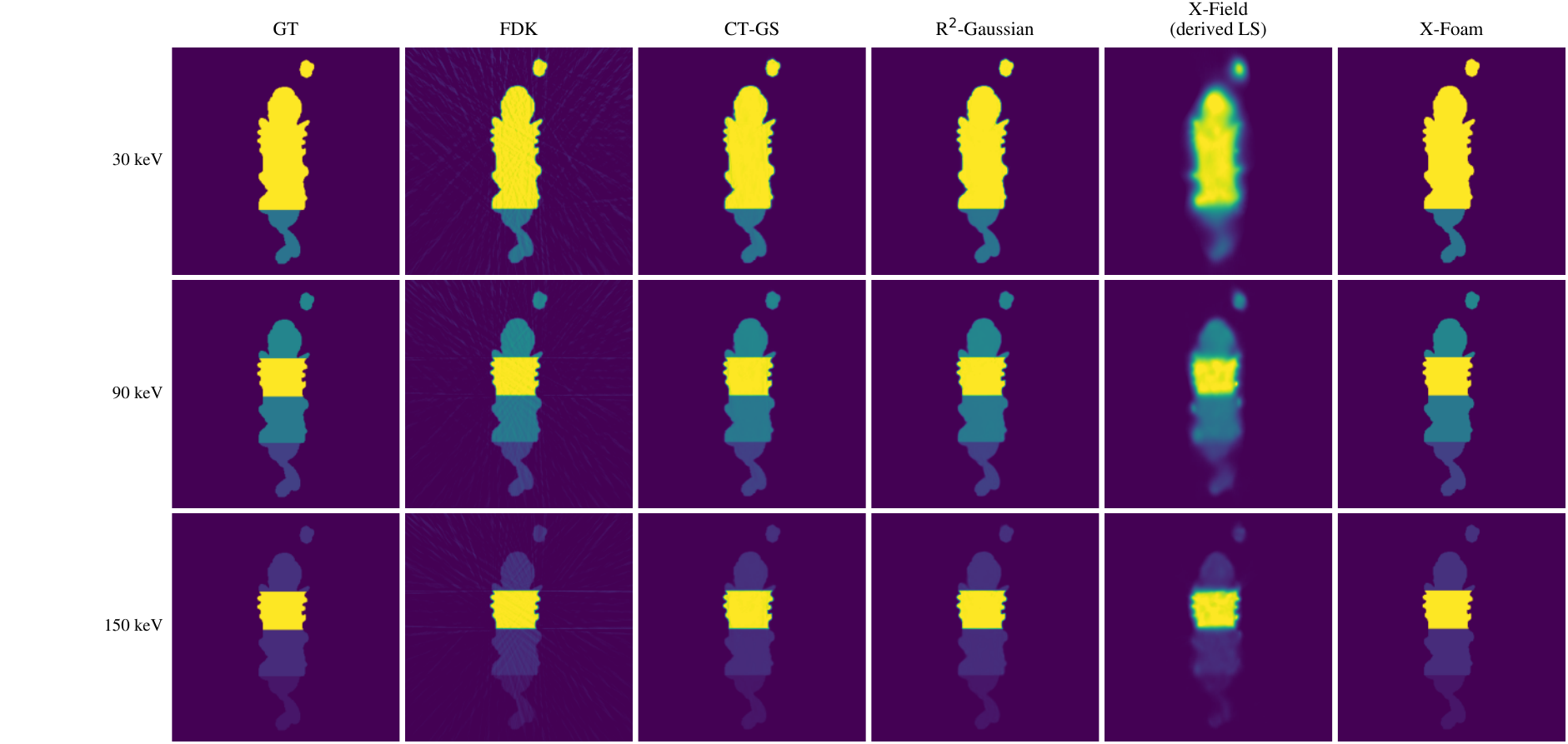}
    \caption{Dragon, 4-material}
\end{subfigure}
\begin{subfigure}[b]{0.49\textwidth}
   \includegraphics[width=\linewidth]{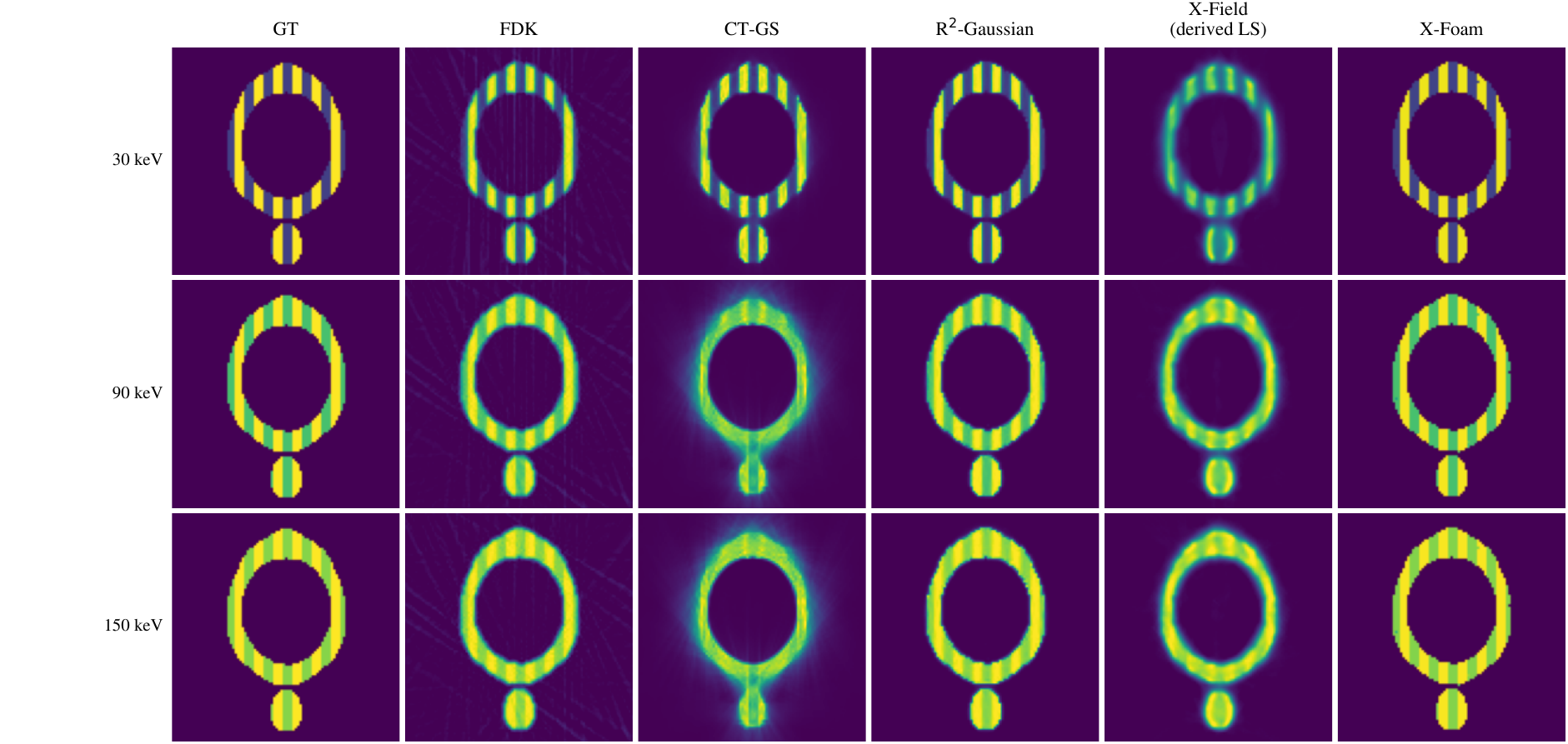}
    \caption{Turtle, 2-material}
\end{subfigure}

\caption{\textbf{Axial reconstruction comparison for sample objects.} Rows show 30, 90, and 150\,keV, respectively. Each method is evaluated at the same central axial voxel. X-Foam finds the best 3D structure of any method.}
\label{fig:sample-axial}
\end{figure*}

We include further reconstruction results on synthetic 3D slice data. These visualizations can be found in Figure~\ref{fig:sample-axial}.

\begin{figure*}[t]
  \centering
  \includegraphics[width=\textwidth]{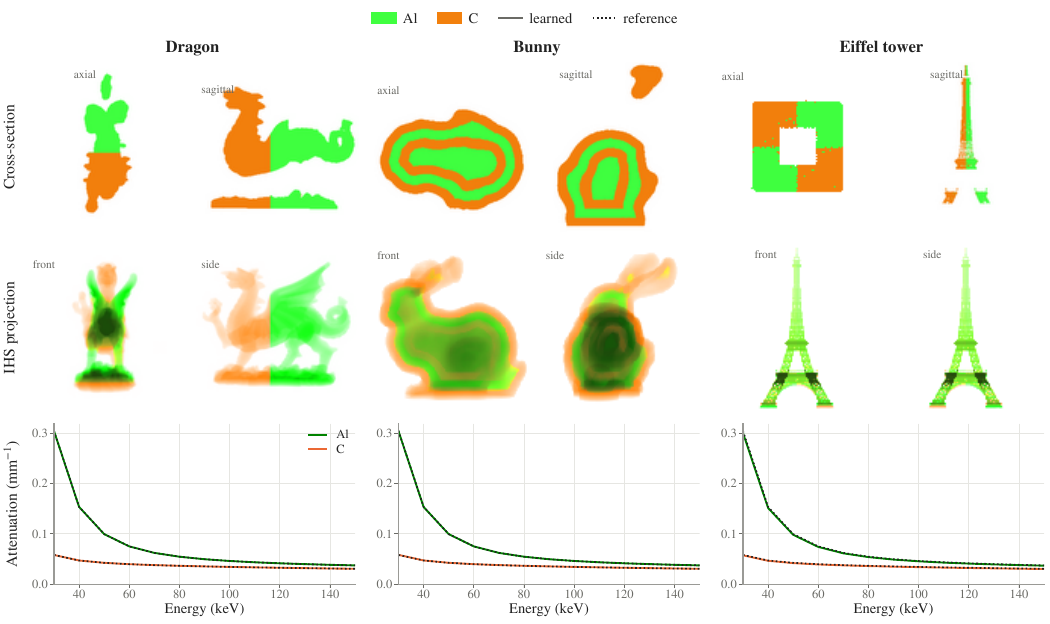}
  \caption{\textbf{Material decomposition from the learned spectral dictionary for two-material (Al / C) scenes.} Top: axial and sagittal cross-sections colored by assigned material. Middle: predicted IHS projections from the front and side; hue encodes material identity and intensity encodes optical depth. Bottom: learned (solid, colored by material) versus reference (dotted black) energy-dependent attenuation curves. X-Foam achieves near perfect material decomposition.}
  \label{fig:material_decomposition_al_c}
\end{figure*}

\subsection{Dictionary Model Implementation Details}
\label{sec:supp-md-impl}
We provide an additional experiment result with objects created with real C and Al without dilution in Figure~\ref{fig:material_decomposition_al_c}.
We fit a learned material dictionary to 13-bin spectral projections of the synthetic Dragon, Bunny and Eiffel tower scenes with $400\times400$ detector.

\paragraph{Dictionary model}
Each cell $i$ stores logits $\mathbf{z}_i\in\mathbb{R}^K$ over $K$ material atoms. Its attenuation is
\begin{gather}
  \boldsymbol{\mu}_i=\mathbf{D}\,\boldsymbol{\nu}_i,\qquad
  \boldsymbol{\nu}_i=\mathrm{softmax}\!\left(\mathbf{z}_i/\tau_t\right),
  \label{eq:supp-dictionary}\\
  D_{em}=\max(q_{em},0)/s_u ,
  \nonumber
\end{gather}
where $q_{em}$ are the raw dictionary parameters, and $q_{em}\ge0$ is enforced by projection after every Adam step.
The first column of $\mathbf{D}\in\mathbb{R}^{13\times K}$ is air and is fixed to zero.
The scale $s_u$ converts normalized units to mm$^{-1}$
($s_u=100$ for Dragon and Bunny, $64$ for the Eiffel tower).
The dictionary learning rate is $s$ times the logit learning rate (50 for Al--C, 5 for four materials).
The dictionary is initialized randomly and learned blindly; ground-truth curves are used only for evaluation.

\paragraph{One-hot annealing}
The temperature decays exponentially (log-linearly) from $\tau_0$ to $\tau_T$ over the $T$ training iterations:
\begin{equation}
  \tau_t=\tau_0^{\,1-t/T}\,\tau_T^{\,t/T}.
\end{equation}
With $\tau_0=1$ and $\tau_T=0.01$, the weights $\boldsymbol{\nu}_i$ go from a soft mixture to nearly one-hot.
Assignments stay soft throughout (no straight-through hard assignment and no hold phase).
The trained model is decoded with $\tau_T$, and material label maps take $\arg\max_m \nu_{im}$.

\begin{table}[t]
\centering
\footnotesize
\setlength{\tabcolsep}{4pt}
\caption{Shared hyperparameters for material decomposition.}
\label{tab:supp-md-shared}
\begin{tabularx}{\columnwidth}{@{}l>{\raggedright\arraybackslash}X@{}}
\toprule
Parameter & Value \\
\midrule
Optimizer & Adam, $\epsilon=10^{-15}$ \\
Iterations & 5{,}000 \\
Rays / batch & $10^6$ (13 energy bins) \\
Views (train / test) & 288 / 72, $400\times400$ px \\
Initial cells & 14{,}000 (9{,}000 LS + 5{,}000 random) \\
Max.\ cells & 500{,}000 \\
Densification & $\times1.15$, it.\ 100--4{,}400 \\
Freeze positions & it.\ 4{,}800 \\
Position LR & $10^{-4}\!\rightarrow\!5\times10^{-5}$, cosine \\
Logit LR & $0.13\!\rightarrow\!0.013$, 100-it.\ warmup, cosine \\
Dictionary LR & $s\times$ logit LR \\
\midrule
Dict.\ mapping & linear + projection, $D=\max(q,0)/s_u$ \\
LR multiplier $s$ & 50 (Al--C), 5 (Al, C, Gd, I) \\
Dict.\ init & $0.2\,(m-1)\,|\mathcal{N}(0,1)|$; air $\equiv0$ \\
Logit init & $0.1\,|\mathcal{N}(0,1)|$ \\
Unit scale $s_u$ & 100 (Dragon, Bunny), 64 (Eiffel) mm/unit \\
Temperature & $1.0\!\rightarrow\!0.01$, exponential, no hold \\
Hard assignment & none (soft throughout) \\
Label decoding & $\arg\max_m \mathrm{softmax}(\mathbf{z}_i/\tau_T)_m$ \\
Regularization & none \\
\bottomrule
\end{tabularx}
\end{table}

\section{Robustness to Sparse and Noisy Measurements}
\begin{figure*}[t]
\centering
\includegraphics[width=\linewidth]{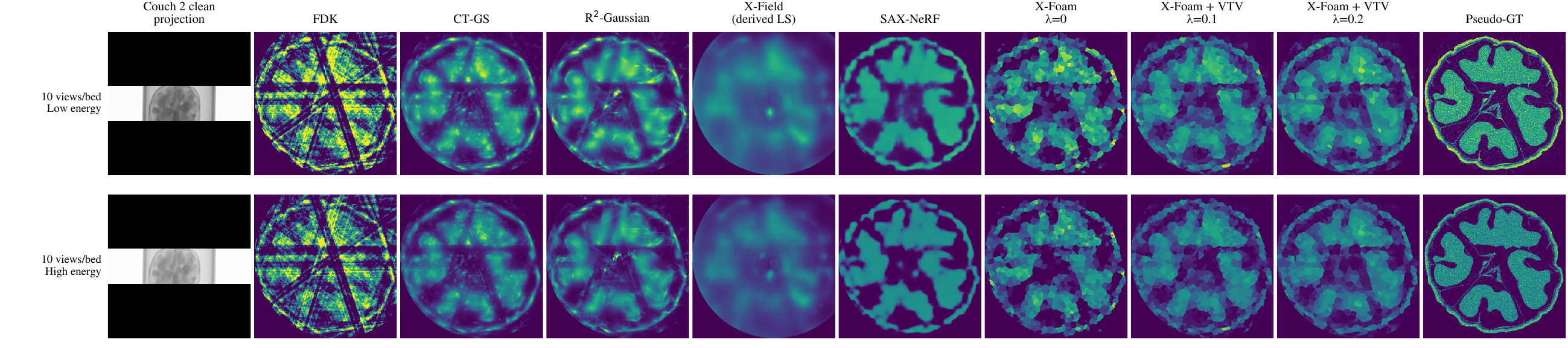}
\par\medskip
\includegraphics[width=\linewidth]{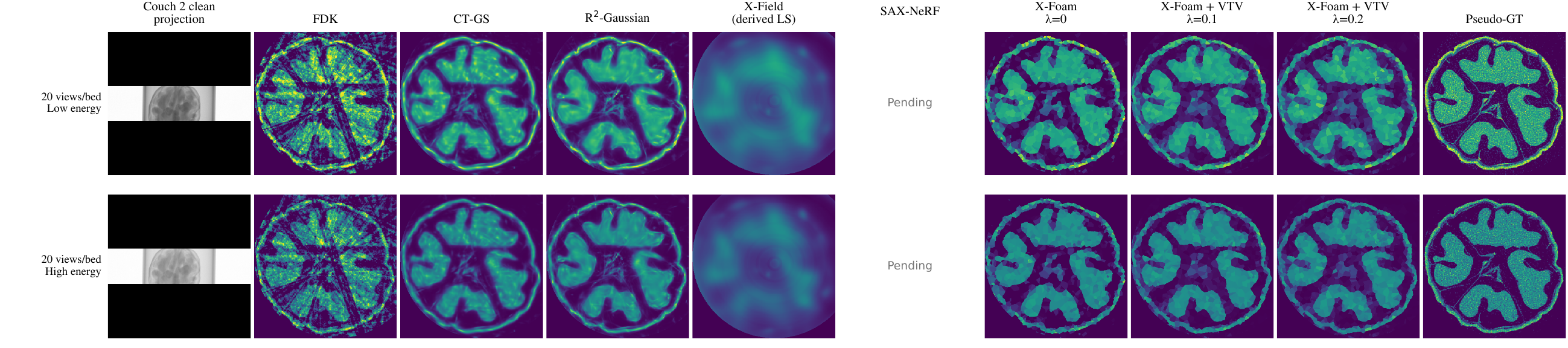}
\caption{\textbf{Walnut-focused axial reconstruction comparison on real PCCT data with no added noise.} The upper rows uses 10 training angles per bed and the lower rows uses 20. The pseudo-GT is an all-bed/all-view nonnegative LS reconstruction (5760 views, 1000 iterations per channel), including previously held-out views. X-Foam accurately reconstructs the scene with high fidelity, despite the lower parameter count.}
\label{fig:clean-pcct-walnut-10-20views}
\end{figure*}

In this section, we provide more results for the sparse view and noisy experiment.
We provide full axial slice results on the real sparse view walnut dataset without noise, shown in Figure~\ref{fig:clean-pcct-walnut-10-20views}.

\begin{figure*}[htbp]
    \centering
    \begin{subfigure}[b]{0.33\textwidth}
        \centering
        \includegraphics[width=\textwidth]{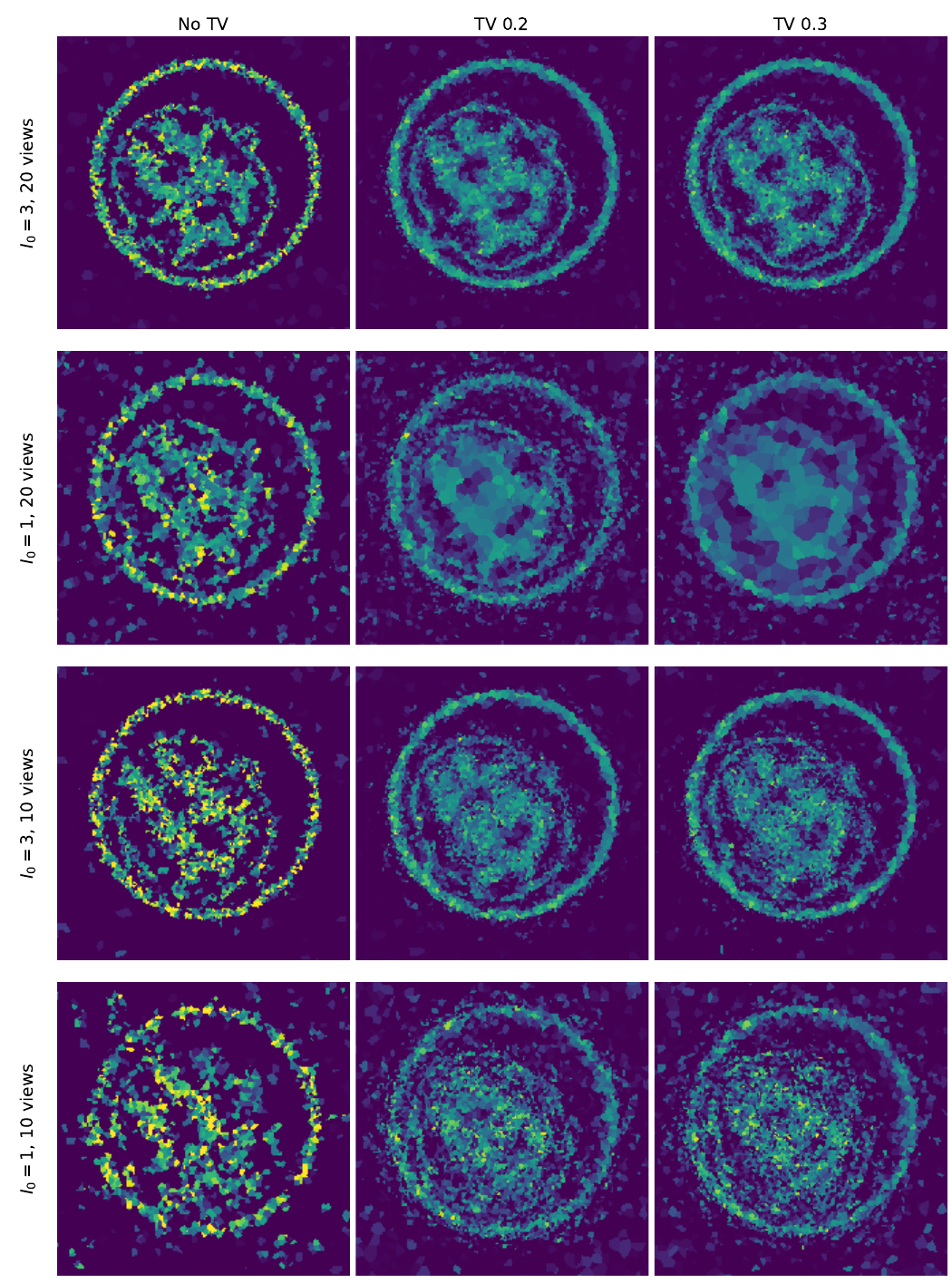} 
        \caption{Axial}
        \label{fig:sub1}
    \end{subfigure}
    \hfill 
    \begin{subfigure}[b]{0.33\textwidth}
        \centering
        \includegraphics[width=\textwidth]{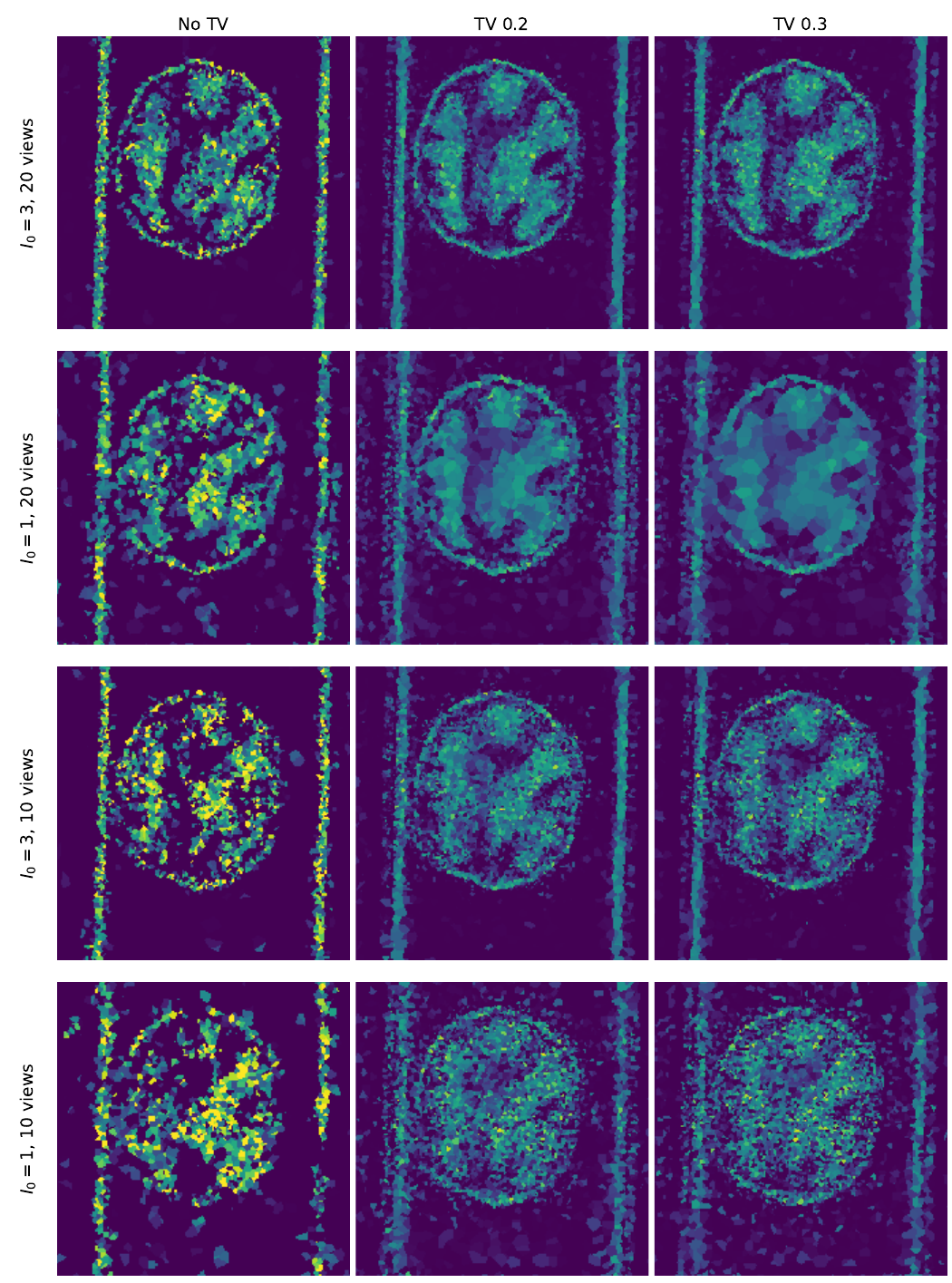} 
        \caption{Sagittal}
        \label{fig:sub2}
    \end{subfigure}
    \begin{subfigure}[b]{0.33\textwidth}
        \centering
        \includegraphics[width=\textwidth]{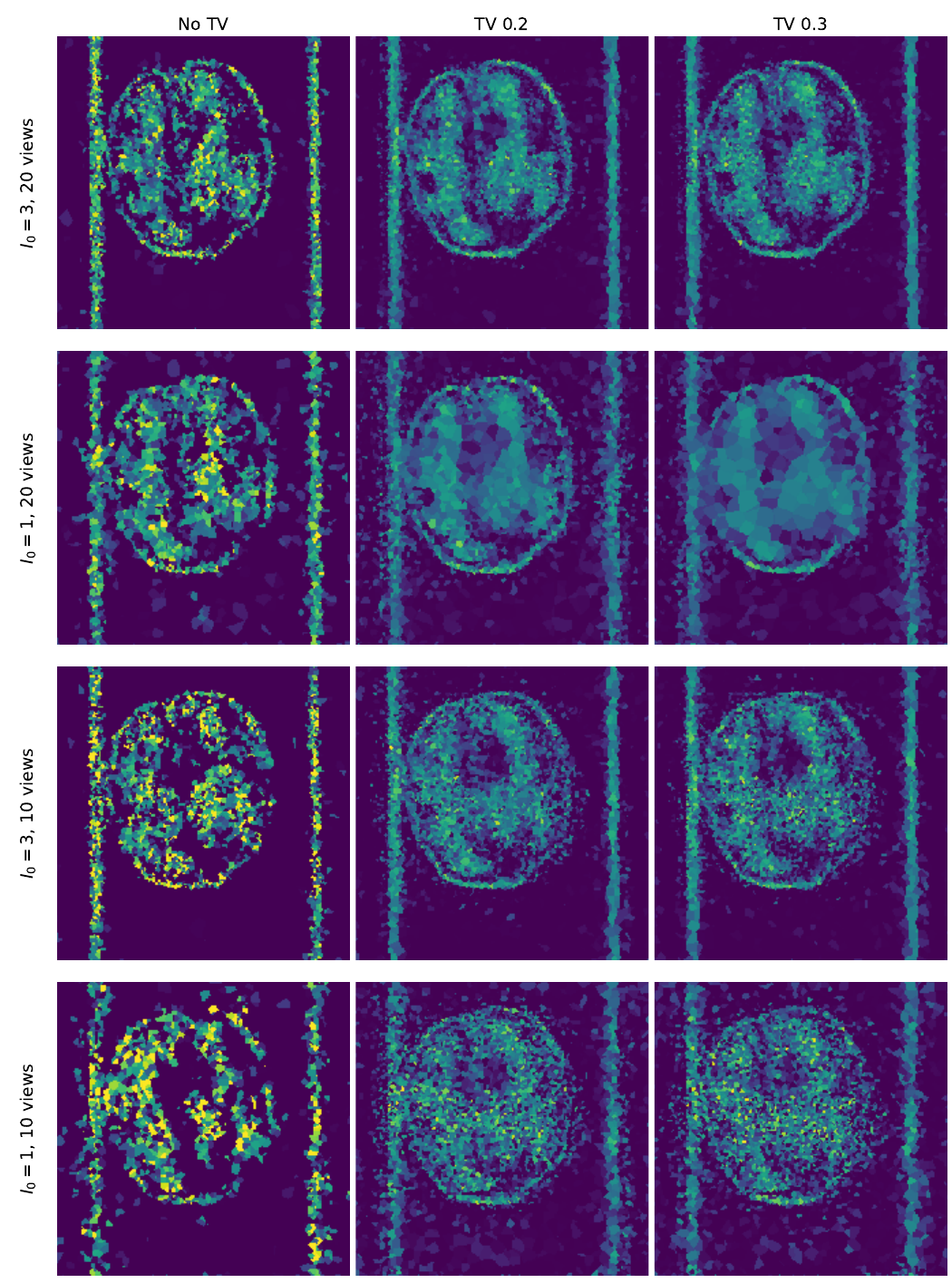} 
        \caption{Coronal}
        \label{fig:sub3}
    \end{subfigure}
    
    \caption{\textbf{Ablation results for sparse view and noisy reconstruction.} This contains axial,  sagittal, and coronal cross-sections of the walnut for different view and noise settings as well as graph TV weights. Columns corresponds to views and Poisson noise levels while rows corresponds to TV weight value: 0 and 0.2}
    \label{fig:graph-tv-ablation}
\end{figure*}

\begin{figure*}[t]
  \centering
   \includegraphics[width=1\linewidth]{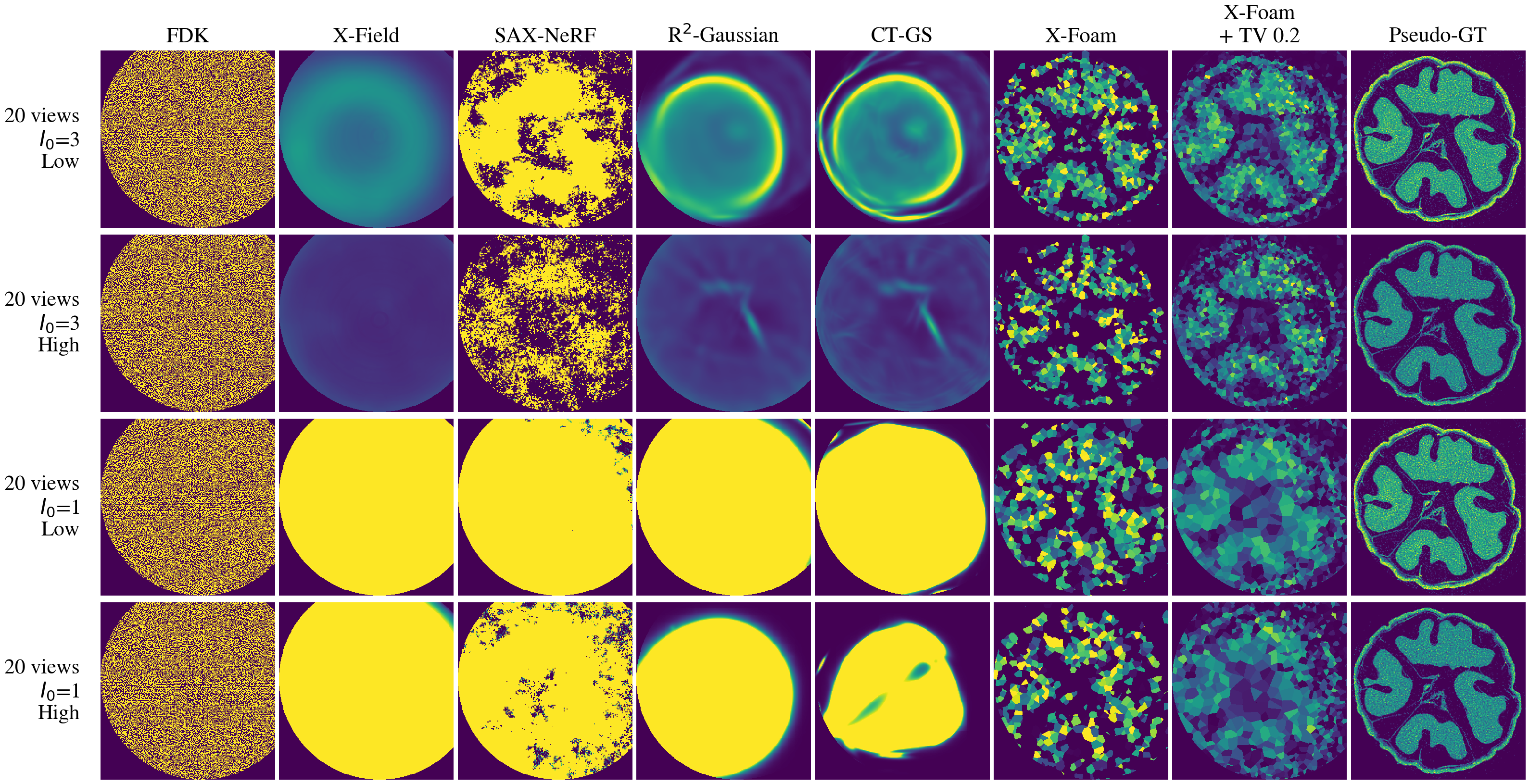}
   \includegraphics[width=1\linewidth]{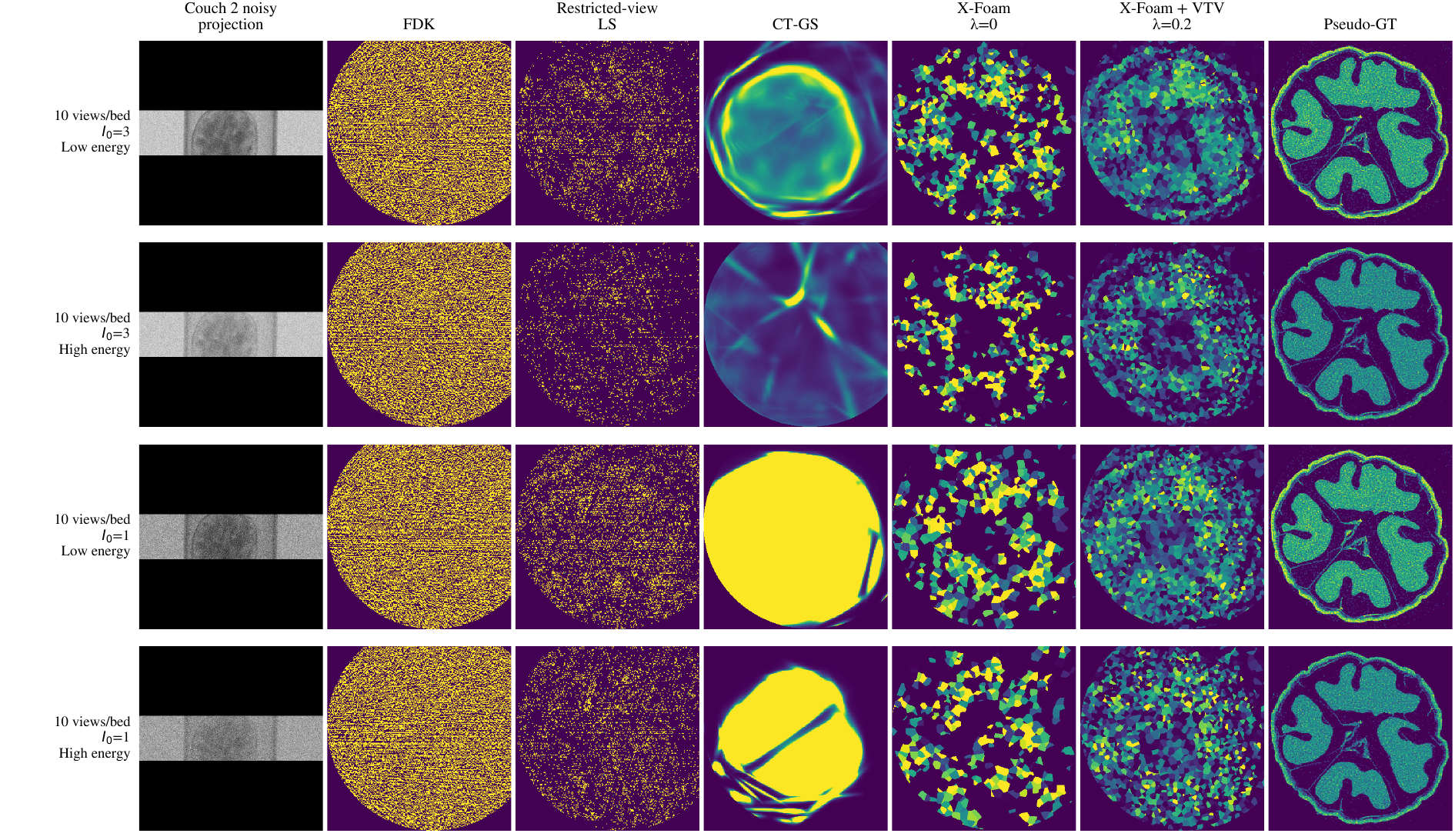}
   \caption{\textbf{Walnut-focused axial reconstruction comparison on real PCCT data with with heavy Poisson noise and sparse view angles}. View and photon count is labeled. X-Foam performs far better than baseline methods, especially when paired with Graph TV. This demonstrates X-Foams robustness in sparse reconstructions as low as 10 views and heavy noise as low as single photon.}
   \label{fig:extreme-aquisistion}
\end{figure*}

Figure~\ref{fig:extreme-aquisistion} shows axial cross-sections for different methods, with number of views 20 and 10 and noise levels $I_0=3$ and $I_0=1$.
It is apparent from the figure that our model is robust to these extreme acquisition conditions.

\subsection{Implementation Details}
\label{sec:supp-noise-impl}
We reconstruct the real PCCT walnut from two energy channels (low and high bin) with four bed positions.
We train on 10 or 20 views per bed (40 or 80 in total).
Poisson noise is applied with incident counts $I_0\in\{1,3\}$.
Because the data are noisy, the loss is $\ell_\beta$ on transmissions ($g(T)=T$).
To regularize, we alternate gradient steps with a graph TV step on the cell attenuations.
The weights are computed once per application.
After each application, the Adam moments of the attenuation parameters are reset.
$\lambda=0$ is the unregularized model.

\begin{table}[t]
\centering
\footnotesize
\setlength{\tabcolsep}{4pt}
\caption{Hyperparameters for the sparse-view, noisy PCCT walnut.
All 12 runs share these settings and differ only in $I_0$, views and $\lambda$.}
\label{tab:supp-noise-shared}
\begin{tabularx}{\columnwidth}{@{}lX@{}}
\toprule
Parameter & Value \\
\midrule
Optimizer & Adam, $\epsilon=10^{-15}$ \\
Loss & $\ell_\beta$ on transmission $T$, $\beta=1$ \\
Iterations & 5{,}000 \\
Rays / batch & $10^6$ (2 energy channels) \\
Training views & 10 or 20 per bed, 4 beds \\
Initial / max.\ cells & 500 / 2{,}500{,}000 \\
Densification & $\times1.15$, it.\ 100--4{,}500 \\
Freeze positions & it.\ 4{,}700 \\
Position LR & $10^{-4}\!\rightarrow\!5\times10^{-5}$, cosine \\
Attenuation LR & $0.13\!\rightarrow\!0.013$, 100-it.\ warmup, cosine \\
\midrule
TV weight $\lambda$ & $\{0,\,0.2\}$ \\
$\sigma_s$ / $\sigma_f$ & 1.0 / 10.0 \\
TV interval & every 50 it. \\
TV range & it.\ 1{,}000--4{,}500 (71 applications) \\
\bottomrule
\end{tabularx}
\end{table}

\subsection{Ablation on Graph Regularization}
We provide ablation results on graph regularization weight on Figure~\ref{fig:graph-tv-ablation}.

\section{Metal Artifact Reduction}
\label{sec:supp-mar}
We reconstruct the real walnut with metal rods from the polychromatic benchmark of \cite{Splat-Polychromatic}.
It has 720 training projections on a $512\times512$ detector.
Each cell stores per-site coefficients $(a_i,b_i)$ that define a 50-bin attenuation curve
$\mu_i(E)=a_i+b_i\,f(E)$ over 10--90\,keV, where $f$ and the spectral exponent $\gamma=0.8$ follow \cite{Splat-Polychromatic}.
The baseline uses $\ell_\beta$ on log-projections.
The L1 + SSIM variants use the loss of \cite{Splat-Polychromatic},
$\mathcal{L}=\|\hat{\mathbf{P}}-\mathbf{P}\|_1+0.25\,(1-\mathrm{SSIM}(\hat{\mathbf{P}},\mathbf{P}))$,
with an $11\times11$ Gaussian window ($\sigma=1.5$).
The Alternating Graph Median replaces $a_i$ and $b_i$ of each cell independently by their medians over the cell and its Delaunay neighbours.
After each application, the Adam moments of the coefficients are reset.

\section{Efficient Polychromatic Rendering}

In the Section~\ref{sec:efficient-rendering}, we stated that 
when the number of spectral basis functions is small compared to the number of energy channels, ray integration can be performed more efficiently by accumulating basis coefficients along each ray rather than attenuation values at every channel.
We rigorously show that here.

In Eq.~\ref{eq:basis-representation}, we represented the energy-dependent attenuation of each cell with spectral basis functions $\{\psi_b(E)\}_{b=0}^B$ as
\begin{equation}
    \mu_i(E)=\sum_{b=1}^{B}\nu_{ib}\psi_b(E),
\end{equation}
where $B$ is the number of basis functions.
And according to Eq.~\ref{eq:ray-attenuation}, the ray attenuation is
\begin{equation}
    a_{r}(E)
    =
    \sum_{i=1}^{N}\ell_{ri}\,\mu_{i}(E).
\end{equation}
By linearity, this can be evaluated as
\begin{equation}
\underbrace{\sum_i\ell_{ri}\sum_b \nu_{ib}\psi_b(E)}
_{\text{expand each cell spectrum, then integrate}}
=
\underbrace{\sum_b\left(\sum_i\ell_{ri}\nu_{ib}\right)\psi_b(E)}
_{\text{integrate coefficients, then expand once per ray}},
\label{eq:efficient-rendering}
\end{equation}
where $\ell_{ri}$ is the length of ray $r$ within cell $i$.

The left side of Equation \ref{eq:efficient-rendering} expands each cell spectrum and then computes the ray integral for each channel, whereas the right side computes the ray integral for coefficients and then expands the spectrum. 
When the number of basis functions is less than the number of channels ($B < C$) the second computation is more efficient.
\begin{equation}
\underbrace{\mathcal O(N_rC)}
_{\text{direct dense-energy accumulation}}
\longrightarrow
\underbrace{\mathcal O(N_rB),}
_{\text{basis accumulation and spectral integration}}
\label{eq:efficiency-bounds}
\end{equation}
$N_r$ is the total number of rays calculated by number of detector pixels times projection angles. 
Thus, only $B$ coefficients need to be accumulated during ray traversal,
after which the attenuation spectrum can evaluated at $Q$ energy samples
and integrated into $C$ detector channels. 

This rearrangement is algebraically exact for the chosen spectral basis.
Coupled with our Voronoi representation, this formulation enables X-Foam to compute exact ray integrals through the represented attenuation field and near-exact polychromatic energy integrals with sufficiently fine energy sampling, without additional ray traversal.

We specifically used this technique in metal artifact reduction experiment to do polychromatic rendering only computing ray integrals for spectral coefficients $a$ and $b$. 
Then expanding the spectrum in 15 energy channels.